\documentclass[letterpaper,11pt]{article}%
\ifdefined\pdfminorversion\pdfminorversion=7\fi
\usepackage[margin=1in]{geometry}
\usepackage{makecell}
\usepackage{color, xcolor, graphicx}
\usepackage[bookmarks, colorlinks=true, plainpages = false, citecolor = darkblue, linkcolor = chicago-maroon, anchorcolor = red, urlcolor = chicago-maroon]{hyperref}
\usepackage{url}
\usepackage{amsmath, amsfonts, amsthm, amssymb, bm, bbm, verbatim, dsfont,
mathtools, mathrsfs}
\usepackage{orcidlink}
\usepackage{etoolbox}
\usepackage{titlesec}
\usepackage{almendra}
\usepackage{authblk}
\usepackage{array}
\usepackage{booktabs}
\usepackage{multirow}
\usepackage{multicol}
\usepackage{float}
\usepackage{pgf,tikz}
\usepackage{tikz-cd}
\usepackage{subcaption}
\usepackage[nameinlink]{cleveref}
\usepackage[round]{natbib}
\usepackage[utf8]{inputenc}
\usepackage[T1]{fontenc}
\usepackage{nicefrac}
\usepackage{pdfpages}
\usepackage{lmodern}
\usepackage{tabu}
\usepackage{enumitem}
\usepackage{setspace}
\usepackage{bbold}
\usepackage{amsmath}
\usepackage{amsfonts}
\usepackage{amssymb}
\usepackage{graphicx}%
\providecommand{\U}[1]{\protect\rule{.1in}{.1in}}
\definecolor{chicago-maroon}{RGB}{128,0,0}
\definecolor{darkblue}{rgb}{0.0, 0.0, 0.55}
\providecommand{\keywords}[1]{\textbf{Keywords: } #1}
\usetikzlibrary{arrows,shapes.arrows,shapes.geometric,shapes.multipart,fit,automata,decorations.pathmorphing,positioning}
\tikzset{
		>=stealth',
		true/.style={
		rectangle,
		draw=black, very thick,
		text width=6.5em,
		minimum height=2em,
		text centered,
		fill=gray, opacity = 0.5},
	punkt/.style={
		rectangle,
		rounded corners,
		draw=black, very thick,
		text width=6.5em,
		minimum height=2em,
		text centered},
	est/.style={
		circle,
		draw=black, very thick,
		text centered},
	shade/.style={
		circle,
		draw=black, very thick, fill=gray!50,
		text centered},
	weight/.style={
		circle,
		draw=black, very thick,
		text width=6.5em,
		minimum height=2em,
		text centered},
		pil/.style={
		->,
		thick,
		shorten <=2pt,
		shorten >=2pt,},
	double/.style={
		<->,
		thick,
		shorten <=2pt,
		shorten >=2pt,},
	dash/.style={
		dashed,
		thick,
		shorten <=2pt,
		shorten >=2pt,},
	dashdouble/.style={
		<->,
		dashed,
		thick,
		shorten <=2pt,
		shorten >=2pt,}
}
\makeatletter 
\newcolumntype{C}[1]{>{\centering\arraybackslash}p{#1}}

\def\var{\mathsf{var}}
\def\cov{\mathsf{cov}}

\renewcommand{\hat}{\widehat}
\renewcommand{\tilde}{\widetilde}
\newcommand{\myreferences}{Master.bib}
\theoremstyle{plain}

\theoremstyle{definition}

\newtheorem{remark}{Remark}

\newtheorem*{remark*}{Remark}
\def\bbP{\mathbb{P}}
\def\bbE{\mathbb{E}}

\def\bbR{\mathbb{R}}

\newcommand\indep{\protect\mathpalette{\protect\independenT}{\perp}}
\def\independenT#1#2{\mathrel{\rlap{$#1#2$}\mkern2mu{#1#2}}}

\def\I{\mathrm{I}}

\def\diff{\mathrm{d}}

\def\ols{\mathrm{ols}}
\def\lr{\mathrm{unadj}}
\def\km{\mathrm{dof}}
\def\ploo{\mathrm{ploo}}
\def\cloo{\mathrm{cloo}}
\def\loo{\mathrm{loo}}

\def\ora{\mathrm{oracle}}

\begin{document}

\title{Bias-reduced covariate adjustment for survival outcomes \\ in randomized controlled trials with leave-one-out}


\author[1]{Jiahan Zhu\thanks{\href{zjh20220730@sjtu.edu.cn}{zjh20220730@sjtu.edu.cn}.}}

\author[1,2]{Lin Liu\orcidlink{0000-0002-9883-7962}\thanks{\href{linliu@sjtu.edu.cn}{linliu@sjtu.edu.cn}.}}

\author[3,4]{Kelly Van Lancker\orcidlink{0000-0003-3458-3788}\thanks{\href{kelly.vanlancker@ugent.be}{kelly.vanlancker@ugent.be}.}}

\author[5]{Xin Zhang\orcidlink{0000-0001-9894-2634}\thanks{\href{xin.zhang6@pfizer.com}{xin.zhang6@pfizer.com}. The last three authors are co-corresponding authors and are alphabetically listed with equal contributions.}}

\affil[1]{School of Mathematical Sciences, Shanghai Jiao Tong University}

\affil[2]{Institute of Natural Sciences, MOE--LSC, SJTU--Yale Joint Center for Biostatistics and Data Science, Shanghai Jiao Tong University}


\affil[3]{Department of Mathematics, Computer Science and Statistics, Ghent University}

\affil[4]{Department of Mathematics and Data Science, Vrije Universiteit Brussel}

\affil[5]{Data Sciences and Analytics, Pfizer Inc.}

\date{\today}
\maketitle
\vspace{-1em}
\begin{abstract}
Survival outcomes are common in randomized controlled trials, for which the log-rank test and the Cox proportional hazards model are widely used to assess treatment effects. Prespecified regression adjustment for prognostic baseline covariates offers an opportunity to improve statistical efficiency. \citet{ye2024covariate} developed a regression-based covariate-adjusted log-rank test that is asymptotically valid and more powerful than the unadjusted test when the covariate dimension $p$ remains fixed as the sample size $n$ grows; they also developed a corresponding covariate-adjusted estimator of the hazard ratio. When $p$ is large relative to $n$, however, bias introduced by regression fitting can affect finite-sample performance. In particular, simulation results suggest that this could happen even at $p / n \approx 0.05$, motivating refinements to this framework. Building on recent advances in leave-one-out (LOO) covariate adjustment, we consider LOO-based bias-reduced covariate-adjusted log-rank tests and hazard ratio estimation. In extensive simulations, these procedures substantially reduce adjustment-induced bias, and greatly improve type-I error and interval coverage calibration. Among the proposed tests, a partial LOO test that preserves full-sample covariate information offers the most favorable power, with greater gains from prognostic adjustment and smaller losses from including nonprognostic covariates. For hazard ratio estimation, the corresponding procedures provide asymptotically valid Wald confidence intervals and exhibit nearly unbiased estimates, improved coverage, and shorter expected interval lengths in the settings examined. A reanalysis of a completed clinical trial illustrates their practical application. Together, these findings support LOO-based bias reduction as a more robust approach to strengthening the finite-sample performance of covariate-adjusted survival analyses in RCTs and provide strong evidence for the partial LOO test to be deployed in trial practice.
\end{abstract}


\newpage

\doublespacing
\allowdisplaybreaks
\nopagebreak

\section{Introduction}
\label{sec:intro}

Survival outcomes (right-censored time-to-event outcomes) are common in randomized controlled trials (RCTs), especially in oncology and cardiology trials \citep{austin2017accounting, del2021evolution, solomon2022dapagliflozin, marceau2024analysis}. Recent regulatory guidelines \citep{FDA2023} recommend adjusting for prognostic baseline covariates, denoted by $X$, with (model-)robust methods to improve efficiency of treatment effect estimation. The methodology behind this recommendation is relatively well developed when the number of covariates $p$ is small relative to the sample size $n$ \citep{yang2001efficiency, tsiatis2008covariate, lin2013agnostic, ma2022regression, guo2023generalized, ye2023toward, cohen2024no, van2024covariate, bannick2025general, zhang2026bias}.

For survival outcomes, \citet{ye2024covariate} proposed a two-step regression-based robust covariate-adjusted log-rank test. First, they linearize the standard log-rank statistic into individual-level contributions \citep{lin1989robust}. Second, they adjust for covariates using ANHECOVA fit by ordinary least squares (OLS) \citep{ma2022regression, ye2023toward}, treating these individual-level contributions as response variables in the OLS. A similar strategy can be used for estimating the marginal hazard ratio (HR) under a Cox proportional hazards model \citep[][Sections~S2.2--S2.3]{ye2024covariate}. When $p$ is fixed, they showed that the resulting OLS-based adjusted test, denoted by $\hat{\chi}_{\ols}$, is asymptotically valid and never less powerful than the unadjusted log-rank test $\hat{\chi}_{\lr}$; when adjusted covariates are truly prognostic, the asymptotic power of $\hat{\chi}_{\ols}$ dominates that of $\hat{\chi}_{\lr}$. However, recent empirical studies showed that $\hat{\chi}_{\ols}$ has inflated type-I error rates in finite samples \citep{backenroth2026practical}. Similar issues arise in covariate-adjusted estimation of HRs, where confidence intervals can exhibit coverage below the nominal level in finite samples; see e.g.\ Table~\ref{tab:main}(b) for results from a simulation study, the setting of which will be described in details toward the end of this section. We write $\hat{\lambda}_{\ast}$ for the HR estimators and $\hat{\chi}_{\ast}$ for the log-rank test statistics, with $\ast$ indexing the method in each case.

To partially address this problem of the adjusted log-rank test, \citet{krotka2026finite} proposed a finite-sample degrees-of-freedom correction to the variance estimator of $\hat{\chi}_{\ols}$ by imposing additional parametric assumptions, such as the Gaussianity of adjusted covariates. We denote their corrected test $\hat{\chi}_{\km}$. Table~\ref{tab:main}(a) shows that such a correction can render the test to be overly conservative, thereby diminishing its power; later in Section~\ref{sec:simulations}, Table~\ref{tab:simulation-cre} shows that $\hat{\chi}_{\km}$ can also suffer from substantial type-I error inflation as the adjustment dimension $p$ increases.

A major source of the type-I error inflation of $\hat{\chi}_{\ols}$ is the bias that the OLS fit introduces when $p$ is large relative to $n$, due to double-use of the data, once in estimating the regression coefficients and another in constructing the adjusted test statistic; the variance estimator of the adjusted test statistic in turn underestimates the true variance for the same reason. This concern is not limited to high-dimensional settings: because RCTs are costly to conduct, sample sizes are often modest, so even a handful of covariates can make $p$ non-negligible relative to $n$. We refer to such a bias as ``own-observation bias'' throughout this paper, following \citet{newey2018cross}. This motivates bias reduction as a natural, model-free approach to restoring the validity of the test. This idea is also applicable to the HR estimation with covariate adjustment to preserve the interval coverage. A growing body of literature develops covariate-adjustment methods that nearly eliminate this own-observation bias, using ideas that trace back to higher-order influence functions (HOIF) or jackknife/leave-one-out (LOO) techniques \citep{robins2008higher, robins2016technical, liu2020nearly, cattaneo2019two, chen2024method, zhao2024hoif, alene2026use}. Most work in this direction considers linear working models \citep{chang2024exact, zhao2024hoif, lu2025debiased, gu2025assumption, abadie2025unbiased, chiang2026regression}. The only exception that we are aware of beyond linear working models in this direction is \citet{zhao2026adjusting}, which concerns generalized linear working models for continuous, binary, and count outcomes, but not for survival outcomes; see also \citet{alene2026use} for a more pedagogical overview and more comprehensive empirical evaluations.

In this paper, we address this gap by bridging the above bias-reduction approach with covariate adjustment of the log-rank test \citep{mantel1966evaluation} and HR estimation under a Cox proportional hazards model \citep{cox1972regression}. In particular, we construct three LOO-based robust covariate-adjusted log-rank tests, two of which almost always enjoy substantially less type-I error inflation while retaining power gains when adjusting for prognostic covariates. We denote these tests by $\hat{\chi}_{\loo}$, $\hat{\chi}_{\cloo}$, and $\hat{\chi}_{\ploo}$. All tests nearly remove the own-observation bias. As we will see empirically, $\hat{\chi}_{\cloo}$ and $\hat{\chi}_{\ploo}$ have protected type-I error rates across all simulation settings conducted in our paper. Another important distinction is that, in the order $(\hat{\chi}_{\loo}, \hat{\chi}_{\cloo}, \hat{\chi}_{\ploo})$, they gradually preserve more covariate information in the data. 

Specifically, since all tests rely on an ANHECOVA-type (OLS) adjustment, they all involve the estimation of $\Sigma := \bbE X X^{\top}$, the population covariance matrix of the covariates. $\hat{\chi}_{\loo}$ estimates $\Sigma$ by computing treatment-specific and control-specific sample covariance matrices with LOO. To our knowledge, this strategy was also considered in earlier important work on covariate adjustment in RCTs \citep{cohen2024no, chiang2026regression}. For $\hat{\chi}_{\loo}$, we estimate the variance using LOO-based influence functions following \citet{cohen2024no} and \citet{zhao2026adjusting}, the estimation error of which may lead to its undesirable testing performance; see Remark~\ref{rem:var loo} later for a discussion. Because treatment assignments are independent of $X$ in completely or Bernoulli randomized experiments (CRE or BRE), $\hat{\chi}_{\cloo}$ instead directly computes the sample version of $\Sigma$ with LOO, without involving treatment assignments. We refer to such a strategy as complete LOO (CLOO) strategy. Finally, by \citet{chang2024exact}, \citet{lu2025debiased}, and \citet{zhao2024hoif}, it is not necessary to use LOO to estimate $\Sigma$ to remove the own-observation bias if treatment assignments are not involved in the estimation process, which leads to an adjusted test based on partial LOO (PLOO) strategy, denoted by $\hat{\chi}_{\ploo}$. The formal definitions of these tests are provided in Section~\ref{sec:new}. We expect that, in general, $\hat{\chi}_{\ploo}$ has better empirical power than $\hat{\chi}_{\cloo}$, and in turn than $\hat{\chi}_{\loo}$. These new tests, especially $\hat{\chi}_{\ploo}$, complement $\hat{\chi}_{\ols}$ when $p$ is large relative to $n$. $\hat{\chi}_{\loo}$ and $\hat{\chi}_{\cloo}$ can be easily implemented in the default R environment and $\hat{\chi}_{\ploo}$ can be directly implemented by our R package \texttt{HOIFCar} on \href{https://cran.r-project.org/web/packages/HOIFCar/index.html}{CRAN}. In similar settings, with the same LOO-based strategies, we can also construct nearly unbiased covariate-adjusted point estimators and asymptotically valid Wald confidence intervals (CIs) for marginal hazard ratios (HRs) under the proportional hazards assumption, further enriching the trial analysts' toolkit. It is worth noting that the validity of our procedure does not rely on the proportional hazards assumption, which is only related to whether our adjusted estimator can be interpreted as an estimator of the marginal HR.

To preview the practical benefit of the proposed methods, Table~\ref{tab:main} reports a small simulation under CRE with $\pi = 0.5$ and $n = 100$ ($70$ events). The event model depends on 15 prognostic covariates with a common coefficient of 0.4, and 10 additional covariates are pure noise. The HRs differ between the two subgroups, and the marginal HR is $1$ under $H_0$. We adjust for the subgroup indicator and the first $p \in \{5, 8, 10, 15, 20, 25\}$ Gaussian covariates, so increasing $p$ beyond 15 adds only noise. All tests are one-sided at level $0.025$, and as a benchmark we include an oracle test $\hat{\chi}_{\ora}$ that uses the true $\Sigma$. The full simulation design is given in Section~\ref{sec:simulations}.

Under $H_{0}$, $\hat{\chi}_{\cloo}$ and $\hat{\chi}_{\ploo}$ stay close to the nominal level for all $p$, comparable to the oracle test $\hat{\chi}_{\ora}$ using the oracle knowledge of $\Sigma$. The OLS-based adjusted log-rank test $\hat{\chi}_{\ols}$ suffers from severe type-I error inflation even at $p = 5$. Upon degree-of-freedom correction in the variance estimation, however, $\hat{\chi}_{\km}$ instead becomes overly conservative. Under $H_{1}$, the LOO-based tests gain power as prognostic covariates are added, and decreases slightly once only noise is added beyond $p = 15$. $\hat{\chi}_{\ploo}$ has higher power than $\hat{\chi}_{\cloo}$ across all $p$. The power of $\hat{\chi}_{\ols}$, by contrast, keeps rising even as noise covariates are added, an apparent gain that is an artifact of the own-observation bias. Marginal HR estimation shows the same pattern (Table~\ref{tab:main}(b)): the OLS-based Wald CIs increasingly undercover as $p$ grows. The PLOO-based CIs have shorter expected lengths than the CLOO-based CIs. These results provide encouraging evidence for the PLOO-based adjusted log-rank tests and Wald CIs to be used in practice. For further details on simulation results, see Section~\ref{sec:simulations} later.

\begin{table}[!htb]
\centering\small
\caption{(a) Empirical rejection rates of the standard log-rank test and various adjusted log-rank tests. (b) Coverage rates and expected lengths of nominal 95\% Wald CIs. Each setting uses 10,000 replications with $n = 100$ and $\pi = 1 / 2$ under CRE.}
\label{tab:main}
\setlength{\tabcolsep}{2pt}
\renewcommand{\arraystretch}{1.05}
\begin{tabular}{@{}*{8}{r}@{\hspace{12pt}}*{8}{r}@{}}
\toprule
\multicolumn{8}{c}{(a) Rejection rates (\%)} & \multicolumn{8}{c}{(b) Marginal HR intervals under $H_0$} \\
\cmidrule(lr){1-8}\cmidrule(lr){9-16}
\multicolumn{8}{c}{$H_0$ true} & \multicolumn{8}{c}{Coverage (\%)} \\
\cmidrule(lr){1-8}\cmidrule(lr){9-16}
$p$ & $\hat{\chi}_{\mathrm{unadj}}$ & $\hat{\chi}_{\mathrm{ols}}$ & $\hat{\chi}_{\mathrm{dof}}$ & $\hat{\chi}_{\mathrm{loo}}$ & $\hat{\chi}_{\mathrm{cloo}}$ & $\hat{\chi}_{\mathrm{ploo}}$ & $\hat{\chi}_{\mathrm{oracle}}$ & $p$ & $\hat{\lambda}_{\mathrm{\lr}}$ & $\hat{\lambda}_{\mathrm{ols}}$ & $\hat{\lambda}_{\mathrm{dof}}$ & $\hat{\lambda}_{\mathrm{loo}}$ & $\hat{\lambda}_{\mathrm{cloo}}$ & $\hat{\lambda}_{\mathrm{ploo}}$ & $\hat{\lambda}_{\mathrm{oracle}}$ \\
\cmidrule(lr){1-8}\cmidrule(lr){9-16}
5 & \multirow{6}{*}{2.53} & 3.35 & 2.34 & 2.72 & 2.46 & 2.44 & 2.38 & 5 & \multirow{6}{*}{95.35} & 93.68 & 95.67 & 95.58 & 95.71 & 95.48 & 95.60 \\
8 &  & 3.80 & 2.35 & 2.71 & 2.28 & 2.28 & 2.31 & 8 &  & 92.34 & 95.24 & 95.24 & 95.32 & 95.31 & 95.30 \\
10 &  & 4.00 & 2.18 & 2.49 & 2.21 & 2.32 & 2.28 & 10 &  & 91.67 & 95.14 & 95.33 & 95.49 & 95.46 & 95.25 \\
15 &  & 5.63 & 2.48 & 2.63 & 2.35 & 2.34 & 2.28 & 15 &  & 88.45 & 94.47 & 95.32 & 95.15 & 95.41 & 95.23 \\
20 &  & 7.77 & 3.15 & 2.66 & 2.30 & 2.32 & 2.44 & 20 &  & 84.04 & 93.35 & 95.26 & 95.07 & 95.17 & 95.10 \\
25 &  & 11.69 & 4.19 & 2.92 & 2.43 & 2.56 & 2.31 & 25 &  & 76.47 & 90.92 & 95.23 & 94.91 & 95.08 & 94.99 \\
\midrule
\multicolumn{8}{c}{$H_1$ true} & \multicolumn{8}{c}{Expected interval length} \\
\cmidrule(lr){1-8}\cmidrule(lr){9-16}
$p$ & $\hat{\chi}_{\mathrm{unadj}}$ & $\hat{\chi}_{\mathrm{ols}}$ & $\hat{\chi}_{\mathrm{dof}}$ & $\hat{\chi}_{\mathrm{loo}}$ & $\hat{\chi}_{\mathrm{cloo}}$ & $\hat{\chi}_{\mathrm{ploo}}$ & $\hat{\chi}_{\mathrm{oracle}}$ & $p$ & $\hat{\lambda}_{\mathrm{\lr}}$ & $\hat{\lambda}_{\mathrm{ols}}$ & $\hat{\lambda}_{\mathrm{dof}}$ & $\hat{\lambda}_{\mathrm{loo}}$ & $\hat{\lambda}_{\mathrm{cloo}}$ & $\hat{\lambda}_{\mathrm{ploo}}$ & $\hat{\lambda}_{\mathrm{oracle}}$ \\
\cmidrule(lr){1-8}\cmidrule(lr){9-16}
5 & \multirow{6}{*}{51.63} & 61.86 & 56.08 & 58.45 & 57.08 & 57.33 & 56.64 & 5 & \multirow{6}{*}{1.007} & 0.873 & 0.946 & 0.936 & 0.934 & 0.930 & 0.941 \\
8 &  & 67.88 & 59.75 & 62.20 & 61.07 & 62.03 & 60.20 & 8 &  & 0.794 & 0.894 & 0.886 & 0.882 & 0.875 & 0.897 \\
10 &  & 72.68 & 63.40 & 65.75 & 64.72 & 65.52 & 62.90 & 10 &  & 0.738 & 0.853 & 0.849 & 0.844 & 0.835 & 0.867 \\
15 &  & 84.80 & 73.95 & 75.96 & 76.03 & 77.40 & 71.37 & 15 &  & 0.592 & 0.736 & 0.742 & 0.735 & 0.724 & 0.787 \\
20 &  & 85.78 & 71.23 & 72.29 & 73.26 & 75.42 & 67.97 & 20 &  & 0.556 & 0.754 & 0.783 & 0.759 & 0.742 & 0.818 \\
25 &  & 86.62 & 67.94 & 66.16 & 70.08 & 72.97 & 64.76 & 25 &  & 0.508 & 0.765 & 0.843 & 0.785 & 0.758 & 0.849 \\
\bottomrule
\end{tabular}
\end{table}

\section{Problem Setup and a Review of Existing Methods}
\label{sec:setup}

In this section, we first introduce the mathematical setup in Section~\ref{sec:notation} and review the benchmark tests $\hat{\chi}_{\lr}$, $\hat{\chi}_{\ols}$, and $\hat{\chi}_{\km}$ in Section~\ref{sec:review}. We then present the proposed LOO-based procedures in the next section (Section~\ref{sec:new}).

\subsection{Notation and setup}
\label{sec:notation}

In this paper, we mainly consider CRE that enroll $n$ subjects and adopt the superpopulation i.i.d.\ framework. Parallel results for stratified randomization (or covariate adaptive randomization) designs follow from the development in \citet{gu2025assumption}.

In CRE, given a prespecified treatment assignment probability $\pi$, we randomly assign $n_{1} := n \cdot \pi$ subjects to the treatment group (coded as $1$) and the rest $n_{0} := n - n_{1}$ subjects to the control group (coded as $0$), with the treatment assignment indicator denoted by $A_{i}$ and $[n] := \{1, 2, \cdots, n\}$. We use $a \in \{0, 1\}$ to denote a generic value of $A$. We denote $T_{i}^{(a)}$ and $C_{i}^{(a)}$ (resp.~$T_{i}$ and $C_{i}$), respectively, as counterfactual (resp.~factual) failure and censoring times, $W_{i}$ as the vector of observed (baseline) covariates, and $X_{i} \in \bbR^{p}$ as the subvector of $W_{i}$ used for covariate adjustment for each $i \in [n]$. Let $n_a = \sum_{i = 1}^{n} \I(A_i = a)$ for $a \in \{0,1\}$ and $\hat\pi := n_1 / n$. We use $\pi$ for the design probability and $\hat\pi$ for the realized treatment proportion. For a generic arm $a$, $\bbP (A_i=a)=\pi^a(1-\pi)^{1-a}$. Under CRE, $\hat{\pi} = \pi$ so we do not distinguish $\hat{\pi}$ and $\pi$ in the main text.

Denote the counterfactual event time and censoring indicator by $U_{i}^{(a)} := \min (T_{i}^{(a)}, C_{i}^{(a)})$ and $\Delta_{i}^{(a)} := \I (T_{i}^{(a)} \le C_{i}^{(a)})$, with the corresponding factual event time $U_i = A_i U_{i}^{(1)} + (1 - A_i) U_{i}^{(0)}$ and censoring indicator $\Delta_i = A_i \Delta_{i}^{(1)} + (1 - A_i) \Delta_{i}^{(0)}$. The counterfactual at-risk and counting processes are then, respectively, $Y_{i}^{(a)} (t) := \I (U_{i}^{(a)} \ge t)$ and $N_{i}^{(a)} (t) := \I (U_{i}^{(a)} \le t, \Delta_{i}^{(a)} = 1)$. Their observed counterparts are $Y_i (t) = A_i Y_{i}^{(1)} (t)+(1 - A_i) Y_{i}^{(0)} (t)$ and $N_i (t) = A_i N_{i}^{(1)} (t) + (1 - A_i) N_{i}^{(0)} (t)$. All integrals below are over a fixed horizon $[0, \tau]$. Let $\lambda^{(a)} (t)$ be the hazard function of $T_{i}^{(a)}$. In RCTs with survival outcomes, the hypothesis of interest is $H_{0}: \lambda^{(0)} (t) = \lambda^{(1)} (t)$ for all $t \in [0, \tau]$ vs. $H_{1}: \lambda^{(0)} (t) \neq \lambda^{(1)} (t)$ for some $t \in [0, \tau]$. In particular, we do not impose the proportional-hazards assumption or any particular outcome regression model for constructing adjusted log-rank tests.

Before reviewing existing tests for $H_{0}$, we introduce some additional notation. For $a \in \{0, 1\}$,
\begin{equation*}
\bar{Y}_{a} (t) := \frac{1}{n} \sum_{i = 1}^{n} \I (A_i = a) Y_i (t), \qquad \bar{Y} (t) := \bar{Y}_0 (t) + \bar{Y}_1 (t), \qquad \bar{N} (t) := \frac{1}{n} \sum_{i = 1}^{n} N_i (t).
\end{equation*}
We also introduce the notation for certain sample moments of the adjusted covariates $X$:
\begin{align*}
& \bar{X} := \frac{1}{n} \sum_{i = 1}^{n} X_i, \, \hat{\Sigma} := \frac{1}{n} \sum_{i = 1}^n X_i X_i^\top, \, \hat{\Sigma}_{a} := \frac{1}{n} \sum_{i = 1}^{n} \frac{\I (A_{i} = a)}{\pi^a(1-\pi)^{1-a}} X_{i} X_{i}^{\top},
\end{align*}
and their population counterparts $\mu := \bbE X$, $\Sigma := \bbE X X^{\top}$ and $\Sigma_{a} := \bbE \Big\{ \frac{\I (A = a)}{\pi^a(1-\pi)^{1-a}} XX^{\top} \Big\}$. Note that $\Sigma = \Sigma_{a}$ by design. As in \citet{ye2024covariate} and \citet{krotka2026finite}, we assume independent censoring $T_{i}^{(a)} \indep C_{i}^{(a)}$ for each $a \in \{0, 1\}$ and positive at-risk probabilities throughout $[0, \tau]$. In addition, we assume that both treatment arms are nonempty, and both $\Sigma$ and $\hat{\Sigma}$ are invertible. Moments of all involved random variables are assumed to exist whenever needed. In the actual implementation, if $\hat{\Sigma}$ or $\hat{\Sigma}_{a}$ happens to be non-invertible, we instead compute their Moore--Penrose pseudo-inverses $\hat{\Sigma}^{-}$ and $\hat{\Sigma}_{a}^{-}$, which reduces to the standard matrix inverses when they are invertible and ridgeless inverses otherwise \citep{abadie2025unbiased}. To further simplify the notation, we assume that $X$ has been centered by $\bar{X}$, unless otherwise stated.

\subsection{Existing procedures in the literature}
\label{sec:review}

With the above preparation, we are ready to review the standard unadjusted log-rank test $\hat{\chi}_{\lr}$, the covariate-adjusted test $\hat{\chi}_{\ols}$ of \citet{ye2024covariate} using ANHECOVA fit by OLS \citep{ye2023toward}, and the test $\hat{\chi}_{\km}$ proposed by \citet{krotka2026finite} with the variance estimator of $\hat{\chi}_{\ols}$ modified by a finite-sample degrees-of-freedom correction.

To define the standard log-rank test, we start by introducing the following statistic
\begin{equation}
\label{eq:main-ulr}
\hat{U}_{\lr} := \frac{1}{n} \sum_{i = 1}^{n} \int_0^\tau \Big\{ A_i - \frac{\bar{Y}_{1} (t)}{\bar{Y} (t)} \Big\} \diff N_i (t).
\end{equation}
The conventional variance estimator of $\sqrt{n}\hat{U}_{\lr}$ is
\begin{equation}
\label{eq:main-vlr}
\hat\sigma_{\lr}^{2} := \int_{0}^{\tau} \frac{\bar{Y}_1 (t) \bar{Y}_0 (t)}{\bar{Y} (t)^2} \diff \bar{N} (t).
\end{equation}
Studentizing \eqref{eq:main-ulr} by \eqref{eq:main-vlr} yields the standard log-rank test statistic $\hat{\chi}_{\lr} := \sqrt{n} \hat{U}_{\lr} /  \hat{\sigma}_{\lr}$. Under $H_0$ and the regularity conditions in \citet{ye2024covariate}, $\hat{\chi}_{\lr} \overset{d}{\to} N (0, 1)$ under CRE/BRE and therefore an asymptotically valid Wald test based on $\hat{\chi}_{\lr}$ can be easily constructed.

The covariate-adjusted log-rank test of \citet[Section~3]{ye2024covariate} is based on an asymptotic linearization of \eqref{eq:main-ulr}. To this end, define $\zeta (t) := \bbE \{A \mid Y (t) = 1\}$ and $p (t) \diff t := \bbE \diff N (t) / \bbE Y (t)$. For $a \in \{0, 1\}$, define the following counterfactual derived outcome
\begin{equation*}
O_i^{(a)} := \int_0^\tau
\{1 - \zeta (t)\}^{a} \zeta (t)^{1 - a} \{\diff N_{i}^{(a)} (t) - Y_{i}^{(a)} (t) p (t) \diff t\}.
\end{equation*}
Under standard regularity conditions in \citet{ye2024covariate},
\begin{equation*}
\hat{U}_{\lr} = \frac{1}{n} \sum_{i = 1}^n \{A_i O_i^{(1)} - (1 - A_i) O_i^{(0)}\} + o_P (n^{-1/2}).
\end{equation*}

The derived (counterfactual) outcome $O_i^{(a)}$ cannot be directly computed from the data: it depends on the unknown functions $\zeta(\cdot)$ and $p(\cdot)$ and on the counterfactual processes $N_i^{(a)}$ and $Y_i^{(a)}$. Replacing $\zeta(t)$ by $\bar{Y}_1(t)/\bar{Y}(t)$, $p(t) \diff t$ by $\diff \bar{N}(t)/\bar{Y}(t)$, and the counterfactual processes by their observed counterparts yields
\begin{equation*}
O_{i, a} := \int_0^\tau
\frac{\bar{Y}_{1 - a} (t)}{\bar{Y} (t)} \Big\{ \diff N_{i} (t) - Y_{i} (t) \frac{\diff \bar{N} (t)}{\bar{Y} (t)} \Big\},
\qquad a\in\{0,1\},
\end{equation*}
which is a plug-in version of $O_i^{(a)}$ when $A_i = a$. Unlike the linearization above, the following identity holds exactly, with no remainder term:
\begin{equation}
\label{eq:main-ulr-decomposition}
\hat{U}_{\lr} = \frac{1}{n} \sum_{i=1}^n \hat{\phi}_{i,\lr}, \qquad \text{where } \hat{\phi}_{i,\lr}:= A_i O_{i,1} - (1-A_i) O_{i,0}.
\end{equation}

In this paper, we use linear working models for covariate adjustment. Let $\beta_a := \Sigma^{-1} \cov (X, O^{(a)})$ denote the population regression coefficient for $O^{(a)}$ on $X$. The OLS-based adjusted test $\hat{\chi}_{\ols}$ uses arm-specific OLS fits. Its arm-specific OLS estimator is
\begin{equation*}
\hat{\beta}_{a, \ols} := \hat{\Sigma}_{a}^{-1} \frac{1}{n} \sum_{i = 1}^{n} \frac{\I (A_{i} = a)}{\pi^a (1 - \pi)^{1-a}} (X_i - \bar{X}_{a}) O_{i, a}.
\end{equation*}
It should be noted that for $\hat{\chi}_{\ols}$ and $\hat{\chi}_{\km}$, we take $X$ as the original covariates without centering and $\bar{X}_{a} := n_{a}^{-1} \sum_{i = 1}^{n} \I (A_{i} = a) X_{i}$, depending on whether $A = a$. Because of the indicator $\I (A_i = a)$, only $O_{i, A_i}$, the derived outcome for the arm that unit $i$ actually received, enters the fit as a response. Let $\hat{\phi}_{i, \ols} := A_{i} O_{i, 1} - (1 - A_{i}) O_{i, 0} + (\pi - A_{i}) X_{i}^{\top} (\hat{\beta}_{1, \ols} + \hat{\beta}_{0, \ols})$. The adjusted log-rank statistic is
\begin{equation*}
\hat{U}_{\ols} := \frac{1}{n} \sum_{i = 1}^{n} \hat{\phi}_{i, \ols} = \hat{U}_{\lr} + \frac{1}{n} \sum_{i = 1}^{n} (\pi - A_{i}) (X_{i} - \bar{X})^{\top} (\hat{\beta}_{1, \ols} + \hat{\beta}_{0, \ols}),
\end{equation*}
where we again note that, unlike in $\hat{\beta}_{a, \ols}$, $X_{i}$ appeared in the definition of $\hat{U}_{\ols}$ is centered by $\bar{X}$, not by the treatment-specific mean $\bar{X}_{a}$. The variance of $\sqrt{n} \hat{U}_{\ols}$ can be estimated by $\hat\sigma_{\ols}^2 := \hat\sigma_{\lr}^2 - \pi (1 - \pi) (\hat{\beta}_{1, \ols} + \hat{\beta}_{0, \ols})^\top \hat\Sigma (\hat{\beta}_{1, \ols} + \hat{\beta}_{0, \ols})$. 
This leads to the following standardized test statistic $\hat{\chi}_{\ols} := \sqrt{n} \hat{U}_{\ols} / \hat{\sigma}_{\ols}$. Under standard regularity conditions and $H_{0}$, when $p = o (\sqrt{n})$, $\hat{\chi}_{\ols} \overset{d}{\to} N (0, 1)$; see \citet{gu2025assumption}. Section~S2.2 of \citet{ye2024covariate} in turn developed an OLS-based adjusted estimator and Wald CI of the marginal HR under the proportional hazards assumption. We refer readers to more details in Appendix~\ref{app:cox-hr}.

Although the test based on $\hat{\chi}_{\ols}$ is asymptotically valid when $p = o (\sqrt{n})$, its finite-sample variance estimator may be downward biased. To partially address this challenge, under fairly strong modeling assumptions (including Gaussian covariates), \citet{krotka2026finite} proposed to modify the variance estimator $\hat{\sigma}^{2}_{\ols}$ by a degree-of-freedom correction under Gaussian designs. Define
\begin{align*}
\Gamma (n_0, n_1, p) := \frac{n}{n - \left( \frac{n_0}{n_1} + \frac{n_1}{n_0} - 1 \right) p - \left( \frac{n_0}{n_1} + \frac{n_1}{n_0} \right)} \left[ 1 + p \left\{ \frac{(n_0 / n)^2}{n_1 - p - 2} + \frac{(n_1 / n)^2}{n_0 - p - 2} \right\} \right].
\end{align*}
The degree-of-freedom corrected variance estimator is $\hat\sigma_{\km}^{2} := \Gamma (n_0, n_1, p) \hat\sigma_{\ols}^2$, yielding the following test statistic $\hat{\chi}_{\km} := \sqrt{n}\hat{U}_{\ols} / \hat{\sigma}_{\km} = \hat{\chi}_{\ols} / \sqrt{\Gamma (n_0, n_1, p)}$. The correction divides $\hat{\chi}_{\ols}$ by $\sqrt{\Gamma (n_0, n_1, p)}$, accounting for the loss of residual degrees of freedom. For fixed $p$, as $\Gamma (n_0, n_1, p) \to 1$ as $n \to \infty$, the correction does not change the asymptotic distribution. Nonetheless, as we demonstrated in Table~\ref{tab:simulation-cre}, the Wald test based on $\hat{\chi}_{\km}$ can still suffer from type-I error inflation due to the bias introduced in the covariate-adjustment step when $p$ is large relative to $n$.


\begin{remark}
Before proceeding, it is worth mentioning another possibly more familiar strategy of constructing pseudo-outcomes similar to $\hat{\phi}_{i, \lr}$ based also on the idea of LOO \citep{andersen2010pseudo, andersen2017causal}. Let $\hat{U}_{\lr}^{(-i)}$ denote the leave-$i$-out log-rank statistic. The LOO-based pseudo-outcome for subject $i$ is then
\begin{equation*}
\tilde{\phi}_{i, \lr} := n \hat{U}_{\lr} - (n - 1) \hat{U}_{\lr}^{(-i)} = \int_{0}^{\tau} \frac{A_{i} \bar{Y} (t) - \bar{Y}_{1} (t)}{\bar{Y} (t) - Y_{i} (t) / n} \Big\{\diff N_{i} (t) - Y_{i} (t) \frac{\diff \bar{N} (t)}{\bar{Y} (t)} \Big\}.
\end{equation*}
$\hat{\phi}_{i, \lr}$ and $\tilde{\phi}_{i, \lr}$ differ only in the denominator, with the former being $\bar{Y} (t)$ and the latter being $\bar{Y} (t) - Y_{i} (t) / n$, so their difference is negligible when the sample size is sufficiently large.
\end{remark}

\section{Leave-one-out Adjusted Procedures}
\label{sec:new}

In this section, we focus on the LOO-based bias reduction procedures for the covariate-adjusted log-rank test. Those approaches are also applicable to marginal HR estimation and inference based on the Cox proportional hazards model. The corresponding details are provided in Appendix~\ref{app:cox-hr}. 

\subsection{Description of the new methods}
\label{sec:PLOO}

As explained in \citet{zhao2024hoif}, \citet{lu2025debiased} and \citet{alene2026use}, when $p$ is large relative to $n$, adjusting for covariates in a linear working model using OLS in the form of $\hat{U}_{\ols}$ can lead to a bias of order $O (p / n)$, unless the linear working model happens to be correctly specified \citep{jiang2025adjustments}. When $p \gtrsim \sqrt{n}$, this bias can lead to severe type-I error inflation for a test based on the incorrect asymptotic statement $\hat{\chi}_{\ols} \overset{d}{\to} N (0, 1)$. This is because $\hat{U}_{\ols}$ is a $V$-statistic and suffers from the own-observation bias \citep{zhao2024hoif, alene2026use}. A natural strategy to eliminate such a bias is to use certain leave-one-out (LOO) estimators of the regression coefficient $\beta_{a}$. We mention in passing that when $\pi = 1 / 2$ so $\pi = 1 - \pi$, the bias of $\hat{U}_{\ols}$ is negligible under $H_{0}$, but the test $\hat{\chi}_{\ols}$ still has type-I error inflation due to an under-estimated variance of $\sqrt{n} \hat{U}_{\ols}$. One could also estimate the variance of $\sqrt{n} \hat{U}_{\ols}$ by LOO-based estimators (such as $\hat{\sigma}_{\ploo}^{2}$ to be defined in the next section) as in \citet{lee2026improving} (see Appendix~\ref{app:ols-studentization} for simulation results). Considering that other treatment assignment probabilities are still quite common in practice and it is also desirable to have a calibrated empirical rejection rate even under $H_{1}$, we recommend that the LOO-based point estimate be directly used instead if the own-observation bias is of great concern. In fact, as demonstrated in Appendix~\ref{app:ols-studentization}, even under $H_{0}$, constructing OLS-based tests with $\hat{\sigma}_{\ploo}$ on the denominator does not necessarily lead to fully satisfying performance.

We begin with defining the partial leave-one-out (PLOO) test $\hat{\chi}_{\ploo}$, which we recommend in practice. Define
\begin{align}
\label{eq:ploo-beta}
\hat{\beta}_{a, \ploo}^{-i} := \hat{\Sigma}^{-1} \frac{1}{n} \sum_{l \neq i} \frac{\I(A_l=a)}{\pi^a(1-\pi)^{1-a}} X_l O_{l,a},
\end{align}
and the PLOO-adjusted contribution for subject $i$ as
\begin{align*}
\hat{\phi}_{i,\ploo} := & A_i O_{i,1}-(1-A_i)O_{i,0}+(\pi-A_i)X_i^\top(\hat{\beta}_{1,\ploo}^{-i}+\hat{\beta}_{0,\ploo}^{-i}).
\end{align*}
The corresponding adjusted log-rank statistic is
\begin{align}
\label{eq:main-uploo}
\hat U_{\ploo} := \frac{1}{n}\sum_{i=1}^n\hat{\phi}_{i,\ploo} = \hat U_{\lr}+\frac{1}{n}\sum_{i=1}^n(\pi-A_i)X_i^\top(\hat{\beta}_{1,\ploo}^{-i}+\hat{\beta}_{0,\ploo}^{-i}).
\end{align}
Again, it should be noted that $X$ is now centered by $\bar{X}$ in the above definitions throughout the rest of this paper. The core of this construction is to retain the full-sample covariate information while leaving out the $i$-th response and treatment assignment in the regression coefficient estimation. It follows from the same principle as the bias-reduced treatment effect estimators of \citet{chang2024exact}, \citet{lu2025debiased}, and \citet{zhao2024hoif}, which recognized that it is not necessary to leave out the $i$-th covariates to reduce the bias. The variance estimator $\hat{\sigma}_{\ploo}^2$ of $\sqrt{n} \hat{U}_{\ploo}$ will be introduced in Section~\ref{sec:var}. Compared to $\hat{\chi}_{\ols}$ proposed in \citet{ye2022inference}, $\hat{\chi}_{\ploo}$ differs only in how $\beta_{a}$ is estimated. As mentioned in Section~\ref{sec:intro} and further demonstrated in Section~\ref{sec:simulations}, $\hat{\chi}_{\ploo}$ generally enjoys greater empirical power than the other LOO-based tests considered below.

Another natural LOO-based test uses the pooled LOO covariance matrix estimator $\hat{\Sigma}^{-i} := \frac{1}{n - 1} \sum_{l \neq i} X_l X_l^\top$ in place of $\hat{\Sigma}$ in the construction of $\hat{U}_{\ploo}$, leaving the rest unchanged. Randomization licenses us to estimate $\Sigma$ using pooled covariate data from both treatment arms, increasing the sample size available for its estimation relative to separate arm-specific estimators. We denote the resulting quantities by $\hat\beta_{a,\cloo}^{-i}$, $\hat{\phi}_{i,\cloo}$, and $\hat U_{\cloo}$. A variance estimator $\hat{\sigma}_{\cloo}^2$ of $\sqrt{n} \hat{U}_{\cloo}$ will be presented in Section~\ref{sec:var}. We refer to the corresponding test as the complete leave-one-out (CLOO) test, denoted by $\hat{\chi}_{\cloo} := \sqrt{n} \hat{U}_{\cloo} / \hat{\sigma}_{\cloo}$, since $\hat{\Sigma}^{-i}$ uses covariate information from both treatment arms.

We also consider the standard leave-one-out (LOO) test. To our knowledge, \citet{chiang2026regression} first considered standard LOO in the covariate-adjustment literature. The standard LOO test is obtained by replacing $\hat{\Sigma}^{-i}$ with the treatment-specific LOO covariance matrix estimator
\begin{align*}
\hat{\Sigma}_{a}^{-i} := \frac{1}{n - 1} \sum_{l = 1, l \neq i}^{n} \frac{\I (A_{l} = a)}{\pi^a(1-\pi)^{1-a}} X_{l} X_{l}^{\top},
\end{align*}
leaving the rest unchanged. We denote the resulting quantities by $\hat{\beta}_{a, \loo}^{-i}$, $\hat{\phi}_{i, \loo}$, and $\hat{U}_{\loo}$. 
We estimate the variance of $\sqrt{n}\hat{U}_{\loo}$ following the influence-function-based approach considered in \citet{cohen2024no} and \citet{zhao2026adjusting}, $\hat{\sigma}_{\loo}^2 := \frac{1}{n}\sum_{i=1}^n\big(\hat{\phi}_{i,\loo}-\hat{U}_{\loo}\big)^2$. The resulting standard LOO adjusted log-rank test is then $\hat{\chi}_{\loo} := \sqrt{n} \hat{U}_{\loo} / \hat{\sigma}_{\loo}$. Because $\hat{\chi}_{\loo}$ estimates $\Sigma$ separately within each treatment arm, it uses fewer observations for each fit, limiting the number of covariates that can be reliably accommodated. We include it as a natural benchmark motivated by foundational work on covariate adjustment \citep{cohen2024no, chiang2026regression}.

Compared with the standard LOO test, $\hat{\chi}_{\cloo}$ preserves more covariate information, while $\hat{\chi}_{\ploo}$ retains the full-sample covariate information. As a reference, we also consider an oracle adjusted log-rank statistic $\hat U_{\ora}$ and the corresponding test $\hat{\chi}_{\ora}$, which replaces $\hat{\Sigma}$ by $\Sigma$, the true population covariance matrix of the adjusted covariates.

\begin{remark}
\label{rem:theory}
In this remark, we discuss the theoretical properties of the three LOO-based tests and their connections to methods for reducing the own-observation bias introduced in covariate adjustment with high-dimensional linear working models. The test $\hat{\chi}_{\loo}$ is based on the standard LOO treatment effect estimator studied by \citet{chiang2026regression}, who establish centered asymptotic normality for their influence-function-based estimator of the average treatment effect when $p=o(n^{3/4})$. The numerator of $\hat{\chi}_{\ploo}$ has the same algebraic structure as the bias-reduced treatment effect estimators developed by \citet{chang2024exact, lu2025debiased, zhao2024hoif, gu2025assumption}. The test $\hat{\chi}_{\cloo}$ replaces the full-sample covariance estimator $\hat\Sigma$ in $\hat{\chi}_{\ploo}$ with the deleted pooled covariance $\hat{\Sigma}^{-i}$. Existing theory establishes that $\hat{\chi}_{\ploo}$ should be asymptotically normally distributed with the correct mean and unit variance under standard regularity conditions when $p = o (n)$ \citep{lu2025debiased, gu2025assumption}, hence facilitating asymptotically valid test. The difference between $\hat{U}_{\cloo}$ and $\hat{U}_{\ploo}$ is negligible when $p = o (n)$, but there could be pronounced when $p \asymp n$. The favorable finite-sample performance of these tests can be explained by the reduction of the leading own-observation bias. As for $\hat{\chi}_{\ploo}$, it retains the full-sample covariate information in estimating $\Sigma$, which partially helps explain its superior empirical power. For another possible reason for its superior finite-sample performance, see Remark~\ref{rem:finite} later.
For implementation, we recommend using the Moore--Penrose inverse whenever the sample covariance matrix is singular. With this convention, the numerator of $\hat{\chi}_{\ploo}$ is closely related to the estimator proposed by \citet{abadie2025unbiased} as the ridge regularization hyperparameter approaches zero. Although we focus on the superpopulation framework, all results of $\hat{\chi}_{\ploo}$ continue to hold in the design-based framework, in view of \citet{zhao2024hoif}.
\end{remark}

\subsection{Variance estimation for \texorpdfstring{$\hat{\chi}_{\ploo}$}{} and \texorpdfstring{$\hat{\chi}_{\cloo}$}{}}
\label{sec:var}

We construct variance estimators for $\hat\chi_{\ploo}$ and $\hat\chi_{\cloo}$. Define the elements of the projection matrix as $H_{i, j} := \frac{1}{n} X_{i}^{\top} \hat{\Sigma}^{-1} X_{j}$ and its diagonal entries as $h_{i} := H_{i, i}$  for $i, j \in [n]$. 

We first focus on $\hat\chi_{\ploo}$, the test that we recommend in practice. We notice the following decomposition of $\hat{U}_{\ploo}$, the corresponding adjusted log-rank statistic:
\begin{align*}
\hat{U}_{\ploo} & = \frac{1}{n} \sum_{i = 1}^{n} \{\pi O_{i}^{(1)} - (1 - \pi) O_{i}^{(0)}\} + \frac{1}{n} \sum_{i = 1}^{n} (A_{i} - \pi) \Big\{ O_{i}^{(1)}+O_{i}^{(0)} - \sum_{1 \leq i \ne  j \leq n} H_{i, j} (O_{j}^{(1)} + O_{j}^{(0)})\Big\}\\
& \quad - \frac{1}{n} \sum_{1 \leq i<j \leq n} (A_i - \pi) (A_j - \pi) H_{i, j} \Big( \frac{O_i^{(1)}+O_j^{(1)}}\pi-\frac{O_i^{(0)}+O_j^{(0)}}{1-\pi} \Big).
\end{align*}
The above expansion divides $\hat{U}_{\ploo}$ into a component independent of treatment assignments $A_{i}$'s, a component linear in the centered treatment assignments $(A_{i} - \pi)$'s, and a pairwise quadratic component related to $(A_{i} - \pi) (A_{j} - \pi)$ for different $i, j$ pairs. The latter two components are related to the variance reduction from covariate adjustment and the additional variability introduced by estimating the regression coefficients. The variance of $\sqrt{n} \hat{U}_{\ploo}$, denoted by $\sigma_{\ploo}^{2}$, then satisfies
\begin{align}
& \sigma_{\ploo}^{2} \nonumber \\
& = n \var \Big[ \frac{1}{n} \sum_{i = 1}^{n} \{\pi O_{i}^{(1)} - (1 - \pi) O_{i}^{(0)}\} \Big] + \frac{\pi (1 - \pi)}{n} \bbE \Big[ \sum_{i = 1}^{n} \Big\{ O_{i}^{(1)} + O_{i}^{(0)} - \sum_{j = 1, j \neq i}^{n} H_{i, j} (O_{j}^{(1)} + O_{j}^{(0)}) \Big\}^2 \Big] \nonumber \\
& \quad + \frac{\pi^{2} (1 - \pi)^{2}}{n} \bbE \Big\{ \sum_{1 \leq i < j \leq n} H_{i, j}^{2} \Big( \frac{O_{i}^{(1)} + O_{j}^{(1)}} \pi - \frac{O_{i}^{(0)} + O_{j}^{(0)}}{1 - \pi} \Big)^{2} \Big\} \nonumber \\
& = \sigma_{\lr}^{2} - \frac{\pi (1 - \pi)}{n} \bbE \Big\{ \sum_{1 \leq i \ne j \leq n} (1 + h_{i} + h_{j} + H_{i,j}) (O_{i}^{(1)} + O_{i}^{(0)}) H_{i, j} (O_{j}^{(1)} + O_{j}^{(0)}) \Big\} =: \sigma_{\ploo, \rm I}^{2} \label{var ploo} \\
& \quad + \frac{1}{n} \bbE \Big[ \sum_{1 \leq i < j \leq n} H_{i, j}^{2} \Big\{ (1 - \pi) (O_i^{(1)} + O_j^{(1)})^{2} + \pi (O_i^{(0)} + O_j^{(0)})^{2} \Big\} \Big] =: \sigma_{\ploo, \rm II}^{2}. \nonumber
\end{align}
Here, $\sigma_{\ploo, \rm I}^{2}$ consists of the variance of the standard log-rank test subtracting the variance reduction from covariate adjustment with the true population regression coefficients, while $\sigma_{\ploo, \rm II}^{2}$ collects the two additional variance contributions due to estimating the regression coefficients using partial LOO. Under standard regularity and moment conditions of \citet{lu2025debiased} and \citet{gu2025assumption}, these two components are of orders $O (1)$ and $O (p / n)$, respectively. We in turn estimate $\sigma_{\ploo, \rm I}^{2}$ simply by its empirical version:
\begin{align*}
\hat{\sigma}_{\ploo, \rm I}^{2} := \hat{\sigma}_{\lr}^{2} - \frac{\pi (1 - \pi)}{n} \sum_{1 \leq i \ne j \leq n} (1 + h_{i} + h_j + H_{i,j}) (O_{i, 1} + O_{i, 0}) H_{i, j} (O_{j, 1} + O_{j, 0}).
\end{align*}
When $p$ is large relative to $n$, the additional variance of order $O (p / n)$ can be substantial in finite samples, and thus needs to be estimated from data. We in turn estimate $\sigma_{\ploo, \rm II}^{2}$ by
\begin{align*}
\hat{\sigma}_{\ploo, \rm II}^{2}
:= \frac{1}{n} \sum_{1 \leq i < j \leq n} H_{i,j}^{2}
\Big\{
(1-\pi)(O_{i,1}+O_{j,1})^{2}
+\pi(O_{i,0}+O_{j,0})^{2}
\Big\}.
\end{align*}
The variance estimator used in $\hat{\chi}_{\ploo}$ simply combines the above two terms $\hat{\sigma}_{\ploo}^{2} := \hat{\sigma}_{\ploo, \rm I}^{2} + \hat{\sigma}_{\ploo, \rm II}^{2}$.

For $\hat{\chi}_{\cloo}$, the corresponding variance estimator is $\hat{\sigma}_{\cloo}^{2} := \hat{\sigma}_{\cloo, \rm I}^{2} + \hat{\sigma}_{\cloo, \rm II}^{2}$, where
\begin{align*}
\hat{\sigma}_{\cloo, \rm I}^{2} & := \hat{\sigma}_{\lr}^{2} - \frac{\pi (1 - \pi)}{n} \sum_{1 \leq i \ne j \leq n} (O_{i, 1} + O_{i, 0}) \Big\{ \frac{2H_{i, j}}{1 - h_{i}} - \sum_{l \ne i, j} \frac{H_{l, i} H_{l, j}}{(1 - h_{l})^{2}} + \frac{H_{i, j}^{2}}{(1 - h_{i}) (1 - h_{j})} \Big\} (O_{j,1} + O_{j,0}), \\
\hat{\sigma}_{\cloo, \rm II}^{2} & := \frac{1}{n} \sum_{1 \leq i < j \leq n} H_{i, j}^{2} \Big\{ (1 - \pi) \Big( \frac{O_{i, 1}}{1 - h_{j}} + \frac{O_{j, 1}}{1 - h_{i}} \Big)^{2} + \pi \Big( \frac{O_{i, 0}}{1 - h_{j}} + \frac{O_{j, 0}}{1 - h_{i}} \Big)^{2} \Big\}.
\end{align*}
Here, factors $(1 - h_{i})^{-1}$'s account for the effect of removing the $i$-th covariate when estimating $\Sigma$.

\section{Empirical Studies}
\label{sec:emp}

In this section, we systematically evaluate the finite-sample performance of the tests covered in this paper using simulation studies and a reanalysis of a completed RCT.

\subsection{Simulation studies}
\label{sec:simulations}

In this section, we evaluate the finite-sample performance of all six tests covered in this paper through simulation experiments: the standard log-rank test $\hat{\chi}_{\lr}$, the OLS-based adjusted test $\hat{\chi}_{\ols}$, the degrees-of-freedom corrected test $\hat{\chi}_{\km}$, and the three LOO-based tests $\hat{\chi}_{\loo}$, $\hat{\chi}_{\cloo}$, and $\hat{\chi}_{\ploo}$. Empirical rejection rates are calculated over the valid repetitions for each test. For $\hat{\chi}_{\ols}$ and $\hat{\chi}_{\km}$, we exclude repetitions with nonpositive estimated variances. When $p$ is large relative to $n$, particularly in the presence of nonprognostic covariates, the arm-specific OLS fits are prone to overfitting, which overstates the variance reduction from covariate adjustment and can yield nonpositive variance estimates. In the comparison, we also consider $\hat{\chi}_{\ora}$ as a benchmark. The variance estimator $\hat{\sigma}_{\ora}^{2}$ used in $\hat{\chi}_{\ora}$ is obtained from $\hat{\sigma}_{\ploo}^{2}$ by replacing $\hat{\Sigma}$ with $\Sigma$ and making a few additional minor adjustments, with details deferred to Appendix~\ref{app:oracle-derivation}. We use 10,000 replications for all simulation experiments. A GitHub repository containing the code to replicate our simulations is available at \href{https://github.com/zhuan123093/Survival-time_to_event}{this link}.

\subsubsection*{Data generating processes}

We first describe the simulation setting reported in Table~\ref{tab:main} in Section~\ref{sec:intro}. The design is CRE with $n = 100$ and $\pi = 1 / 2$. We generate a full covariate vector $W_{i}$ with 25 independent standard Gaussian coordinates. The first 15 covariates are prognostic and the remaining 10 are noise. Entry times are independently drawn from the uniform distribution over $[0, 6]$, and administrative follow-up ends at the calendar time of the $\lceil 0.7 n \rceil$-th event. We use 10,000 replications under each hypothesis. We draw a baseline subgroup indicator $B_i\sim\mathrm{Bernoulli}(1/2)$ and a standard Gaussian error $\varepsilon_i$, independently of each other and of $W_i$. We set
\begin{align*}
Z_i = \frac{0.4\sum_{j=1}^{15}W_{i,j}+\varepsilon_i}{\sqrt{3.4}}, \quad T_i^{(a)} = \frac{-\log\Phi(Z_i)}{\log(2)/12}\exp\{-0.5|B_i-a|-\theta a\}, \quad a\in\{0,1\},
\end{align*}
where $\Phi$ is the standard Gaussian cumulative distribution function. Following \citet{lu2008improving}, we apply the inverse survival transformation to $\Phi(Z_i)$, which is uniformly distributed within each subgroup because $Z_i$ is standard normal and independent of $B_i$. This construction makes the first 15 coordinates of $W_i$ prognostic while preserving exponential event-time distributions after averaging over $W_i$ within each subgroup. The resulting marginal HR also reduces to $\theta$ based on this construction. We set $\theta=0$ under $H_0$ and $\theta=-0.5$ under $H_1$. For subgroups $B_i=0$ and $B_i=1$, the HRs are $(e^{0.5},e^{-0.5})$
under $H_0$ and $(1,e^{-1})$ under $H_1$.Under $H_0$, the marginal HR is 1. Adjustment uses the subgroup indicator and the first $p$ coordinates of $W_i$.

In Appendix~\ref{app:cre-car}, we consider a second simulation setting following \citet{krotka2026finite}, in which the degree-of-freedom corrected OLS-based test $\hat{\chi}_{\km}$ was proposed. We refer to this setting as \textbf{simulation setting 2}. In this setting, when $p$ is relatively low (e.g. $p = 5, 8$), our LOO-based procedures are comparable to $\hat{\chi}_{\km}$ and the corresponding Wald CI for HR. When $p$ becomes larger, our procedures, in particular CLOO- and PLOO-based ones, again perform much better than the existing procedures, in terms of type-I error rates, powers, coverage rates, and the expected interval lengths.



\subsubsection*{Simulation results}

For \textbf{simulation setting 1}, the main results for $\pi = 1/2$ are presented in Table~\ref{tab:main} in Section~\ref{sec:intro}, while Table~\ref{tab:main-2to1} reports additional results for $\pi = 2/3$. We fix $n = 100$ in both cases. Across both tables, $\hat{\chi}_{\ols}$ exhibits type-I error inflation even at $p = 5$. With the degrees-of-freedom correction, $\hat{\chi}_{\km}$ becomes more conservative for relatively small $p$, but still exhibits pronounced type-I error inflation as $p$ increases. Among the LOO-based procedures, $\hat{\chi}_{\cloo}$ and $\hat{\chi}_{\ploo}$ maintain type-I error rates close to the nominal level of $2.5\%$, although $\hat{\chi}_{\cloo}$ can become slightly conservative as $p$ increases. Under $H_{1}$, $\hat{\chi}_{\ploo}$ generally achieves higher empirical power than $\hat{\chi}_{\cloo}$. In contrast, the standard LOO-based test, $\hat{\chi}_{\loo}$, continues to exhibit mild type-I error inflation under $H_{0}$ and lower empirical power under $H_{1}$. The results for marginal HR inference show patterns similar to those observed for the log-rank tests.  When $\pi = 2/3$, even the standard log-rank test $\hat{\chi}_{\lr}$ exhibits slight type I error inflation in our simulations. This finding is consistent with previously documented finite-sample size distortions under unequal allocation \citep{strawderman1997asymptotic}.

Simulation results for \textbf{simulation setting 2} can be found in Appendix~\ref{app:cre-car}, including results for stratified randomization. The conclusions are generally similar. Taken together, our simulation results support $\hat{\chi}_{\ploo}$ as a useful option for covariate adjustment in practice. In the settings examined, it exhibits better type-I error control than $\hat{\chi}_{\ols}$ and $\hat{\chi}_{\km}$, even when $p / n$ is relatively small, say around $0.05$. $\hat{\chi}_{\cloo}$ also provides favorable type-I error control. $\hat{\chi}_{\ploo}$ generally achieves higher power than the other LOO-based tests.

\begin{remark}
\label{rem:var loo}
The standard LOO-based adjusted test $\hat{\chi}_{\loo}$ generally has worse empirical performance than the other two LOO-based tests, $\hat{\chi}_{\cloo}$ and $\hat{\chi}_{\ploo}$. First, using the influence-function-based variance estimator, it also suffers from type-I error inflation as $\hat{\chi}_{\ols}$ and $\hat{\chi}_{\km}$ as $p$ increases, though much less severe. Second, its empirical power is in general smaller than that of $\hat{\chi}_{\cloo}$ and $\hat{\chi}_{\ploo}$. One possible explanation is that $\hat{\chi}_{\loo}$ estimates the covariance matrix separately within each treatment arm, which can become unstable when the smaller arm contains even fewer observations relative to $p$. This instability may increase the variability of $\hat{U}_{\loo}$, which may not be captured by our variance estimator $\hat{\sigma}_{\loo}^{2}$ based on influence functions.
\end{remark}

\begin{remark}
\label{rem:finite}
Intriguingly, consistent with our previous empirical observations in \citet{gu2025assumption}, $\hat{\chi}_{\ploo}$ has an improved empirical power than the oracle test $\hat{\chi}_{\ora}$ with the oracle knowledge of $\Sigma$. This is likely due to self-normalization by using the same sample to estimate $\Sigma$, but a rigorous proof is beyond our scope. Overall, $\hat{\chi}_{\ploo}$ is recommended as a favorable alternative to $\hat{\chi}_{\ols}$.
\end{remark}

\begin{table}[!htb]
\centering\small
\caption{(a) Empirical rejection rates of the standard log-rank test and various adjusted log-rank tests. (b) Coverage rates and expected lengths of nominal 95\% Wald CIs. Each setting uses $n = 100$ (70 events) and $\pi = 2 / 3$ under CRE. For \(\hat{\lambda}_{\mathrm{loo}}\) at \(p=25\), a flat adjusted Cox score sometimes yields very wide intervals, and 9,988 valid replications remain after excluding undefined intervals and those longer than 100.}
\label{tab:main-2to1}
\setlength{\tabcolsep}{2pt}
\renewcommand{\arraystretch}{1.05}
\begin{tabular}{@{}*{8}{r}@{\hspace{12pt}}*{8}{r}@{}}
\toprule
\multicolumn{8}{c}{(a) Rejection rates (\%)} & \multicolumn{8}{c}{(b) Marginal HR intervals under $H_0$} \\
\cmidrule(lr){1-8}\cmidrule(lr){9-16}
\multicolumn{8}{c}{$H_0$ true} & \multicolumn{8}{c}{Coverage (\%)} \\
\cmidrule(lr){1-8}\cmidrule(lr){9-16}
$p$ & $\hat{\chi}_{\mathrm{unadj}}$ & $\hat{\chi}_{\mathrm{ols}}$ & $\hat{\chi}_{\mathrm{dof}}$ & $\hat{\chi}_{\mathrm{loo}}$ & $\hat{\chi}_{\mathrm{cloo}}$ & $\hat{\chi}_{\mathrm{ploo}}$ & $\hat{\chi}_{\mathrm{oracle}}$ & $p$ & $\hat{\lambda}_{\mathrm{unadj}}$ & $\hat{\lambda}_{\mathrm{ols}}$ & $\hat{\lambda}_{\mathrm{dof}}$ & $\hat{\lambda}_{\mathrm{loo}}$ & $\hat{\lambda}_{\mathrm{cloo}}$ & $\hat{\lambda}_{\mathrm{ploo}}$ & $\hat{\lambda}_{\mathrm{oracle}}$ \\
\cmidrule(lr){1-8}\cmidrule(lr){9-16}
5 & \multirow{6}{*}{2.76} & 4.41 & 2.84 & 3.12 & 2.68 & 2.66 & 2.52 & 5 & \multirow{6}{*}{95.20} & 91.90 & 95.10 & 95.26 & 95.05 & 95.06 & 95.18 \\
8 &  & 5.84 & 3.09 & 3.06 & 2.49 & 2.57 & 2.46 & 8 &  & 89.62 & 94.45 & 95.07 & 94.98 & 95.06 & 95.03 \\
10 &  & 6.99 & 3.47 & 3.10 & 2.59 & 2.71 & 2.54 & 10 &  & 86.90 & 93.60 & 94.93 & 94.92 & 94.91 & 95.04 \\
15 &  & 11.45 & 5.05 & 3.12 & 2.26 & 2.57 & 2.30 & 15 &  & 78.44 & 90.19 & 94.79 & 94.56 & 95.00 & 94.97 \\
20 &  & 17.41 & 7.33 & 3.43 & 2.22 & 2.36 & 2.02 & 20 &  & 66.88 & 87.17 & 94.94 & 94.64 & 95.09 & 95.30 \\
25 &  & 23.23 & 7.01 & 3.52 & 2.34 & 2.60 & 2.08 & 25 &  & 55.17 & 86.29 & 94.72 & 94.76 & 94.74 & 94.98 \\
\midrule
\multicolumn{8}{c}{$H_1$ true} & \multicolumn{8}{c}{Expected interval length} \\
\cmidrule(lr){1-8}\cmidrule(lr){9-16}
$p$ & $\hat{\chi}_{\mathrm{unadj}}$ & $\hat{\chi}_{\mathrm{ols}}$ & $\hat{\chi}_{\mathrm{dof}}$ & $\hat{\chi}_{\mathrm{loo}}$ & $\hat{\chi}_{\mathrm{cloo}}$ & $\hat{\chi}_{\mathrm{ploo}}$ & $\hat{\chi}_{\mathrm{oracle}}$ & $p$ & $\hat{\lambda}_{\mathrm{unadj}}$ & $\hat{\lambda}_{\mathrm{ols}}$ & $\hat{\lambda}_{\mathrm{dof}}$ & $\hat{\lambda}_{\mathrm{loo}}$ & $\hat{\lambda}_{\mathrm{cloo}}$ & $\hat{\lambda}_{\mathrm{ploo}}$ & $\hat{\lambda}_{\mathrm{oracle}}$ \\
\cmidrule(lr){1-8}\cmidrule(lr){9-16}
5 & \multirow{6}{*}{50.54} & 62.04 & 53.47 & 55.58 & 54.35 & 54.92 & 54.24 & 5 & \multirow{6}{*}{1.093} & 0.920 & 1.043 & 1.049 & 1.034 & 1.026 & 1.038 \\
8 &  & 69.60 & 57.38 & 58.58 & 57.59 & 58.87 & 56.88 & 8 &  & 0.811 & 0.982 & 1.009 & 0.988 & 0.972 & 1.000 \\
10 &  & 74.42 & 60.84 & 60.17 & 60.26 & 61.82 & 59.23 & 10 &  & 0.737 & 0.935 & 0.984 & 0.955 & 0.934 & 0.975 \\
15 &  & 86.76 & 69.90 & 65.75 & 67.39 & 70.91 & 64.28 & 15 &  & 0.547 & 0.798 & 0.913 & 0.862 & 0.826 & 0.908 \\
20 &  & 88.54 & 65.82 & 54.76 & 61.30 & 67.68 & 59.60 & 20 &  & 0.464 & 0.829 & 1.092 & 0.916 & 0.855 & 0.960 \\
25 &  & 90.39 & 55.93 & 38.17 & 55.72 & 64.55 & 54.56 & 25 &  & 0.377 & 0.955 & 1.790 & 0.977 & 0.883 & 1.012 \\
\bottomrule
\end{tabular}
\end{table}

\subsection{A real data application}
\label{sec:real}

We use all six tests to reanalyze data from the AIDS Clinical Trials Group Study 175 (ACTG175), an RCT of antiretroviral therapies in adults with HIV infection \citep{hammer1996trial}. The reanalysis serves as a proof of concept. We obtained the participant-level data from the publicly available \href{https://rdrr.io/cran/speff2trial/man/ACTG175.html}{\texttt{ACTG175} dataset} in the R package \texttt{speff2trial}. The trial used stratified permuted block randomization based on prior antiretroviral treatment duration. We compare didanosine and zidovudine among the 115 women with prior antiretroviral therapy. There were 16 events among the 59 women who received didanosine and 22 events among the 56 who received zidovudine. We consider three nested adjustment sets with $p \in \{5, 8, 10\}$. At $p = 5$, this set includes baseline CD4 and CD8 counts, Karnofsky score, symptomatic status, and history of intravenous drug use. At $p = 8$, this set adds age, race, and zidovudine use in the 30 days before treatment initiation. At $p = 10$, we further expand this set with prior antiretroviral treatment duration in days and baseline weight.  Table~\ref{tab:actg175-female-logrank} reports the results of various log-rank tests and point estimates. As can be seen, covariate adjustment reduces the estimated standard deviations and increases the magnitude of the log-rank test statistics.  Table~\ref{tab:actg175-female-hr} reports HR estimates and 95\% Wald intervals under a stratified working Cox model. The HR estimates are similar across different methods and different $p$'s. In Appendix~\ref{app:actg175}, we additionally report the results of log-rank tests and HR estimates with 95\% Wald intervals for all participants in the didanosine and zidovudine monotherapy arms who had received prior antiretroviral therapy for more than 52 weeks.

\begin{table}[H]
\centering\small
\caption{Stratified log-rank results for women with prior antiretroviral therapy.}
\label{tab:actg175-female-logrank}
\setlength{\tabcolsep}{5pt}
\renewcommand{\arraystretch}{1.05}
\begin{tabular}{@{}crrrrrrr@{}}
\toprule
 & $p$ & $\hat{\chi}_{\lr}$ & $\hat{\chi}_{\ols}$ & $\hat{\chi}_{\km}$
 & $\hat{\chi}_{\loo}$ & $\hat{\chi}_{\cloo}$ & $\hat{\chi}_{\ploo}$ \\
\midrule
\multirow{3}{*}{$\sqrt{n}\hat U$}
 & 5 & \multirow{3}{*}{-0.5910} & -0.6275 & -0.6275 & -0.6320 & -0.6020 & -0.5955 \\
 & 8 & & -0.6648 & -0.6648 & -0.6747 & -0.6464 & -0.6334 \\
 & 10 & & -0.6517 & -0.6517 & -0.6564 & -0.6176 & -0.6025 \\
\addlinespace[3pt]
\multirow{3}{*}{$\hat{\sigma}$}
 & 5 & \multirow{3}{*}{0.2810} & 0.2610 & 0.2759 & 0.2786 & 0.2724 & 0.2718 \\
 & 8 & & 0.2578 & 0.2810 & 0.2822 & 0.2763 & 0.2749 \\
 & 10 & & 0.2608 & 0.2904 & 0.2868 & 0.2807 & 0.2790 \\
\addlinespace[3pt]
\multirow{3}{*}{$\sqrt{n}\hat U/\hat\sigma$}
 & 5 & \multirow{3}{*}{-2.104} & -2.404 & -2.274 & -2.268 & -2.210 & -2.191 \\
 & 8 & & -2.578 & -2.366 & -2.391 & -2.340 & -2.304 \\
 & 10 & & -2.499 & -2.244 & -2.288 & -2.200 & -2.160 \\
\addlinespace[3pt]
\multirow{3}{*}{$p$-value}
 & 5  & \multirow{3}{*}{0.0354}
 & 0.0162 & 0.0230 & 0.0233 & 0.0271 & 0.0284 \\
 & 8  &
 & 0.0099 & 0.0180 & 0.0168 & 0.0193 & 0.0212 \\
 & 10 &
 & 0.0125 & 0.0248 & 0.0221 & 0.0278 & 0.0308 \\
\bottomrule
\end{tabular}
\end{table}

\begin{table}[H]
\centering\small
\caption{HR estimates and 95\% Wald intervals from the stratified analysis of women with prior antiretroviral therapy.}
\label{tab:actg175-female-hr}
\setlength{\tabcolsep}{6pt}
\renewcommand{\arraystretch}{1.05}
\begin{tabular}{@{}r*{3}{r@{\hspace{4pt}}l}@{}}
\toprule
 & \multicolumn{2}{c}{$\hat{\lambda}_{\lr}$}
 & \multicolumn{2}{c}{$\hat{\lambda}_{\ols}$}
 & \multicolumn{2}{c}{$\hat{\lambda}_{\ploo}$} \\
\cmidrule(lr){2-3}\cmidrule(lr){4-5}\cmidrule(lr){6-7}
$p$ & HR & 95\% CI & HR & 95\% CI & HR & 95\% CI \\
\midrule
5  &       &                & 0.479 & (0.262, 0.877) & 0.493 & (0.263, 0.924) \\
8  & 0.505 & (0.264, 0.966) & 0.458 & (0.252, 0.834) & 0.472 & (0.250, 0.893) \\
10 &       &                & 0.461 & (0.251, 0.846) & 0.490 & (0.257, 0.933) \\
\bottomrule
\end{tabular}
\end{table}

\section{Concluding Remarks}
\label{sec:conclusion}

In this paper, we develop LOO-based bias-reduced covariate-adjusted log-rank tests and HR estimators, building on \citet{ye2024covariate}. The purpose of bias reduction is to improve type-I error calibration while preserving power gains from prognostic adjustment, when $p / n$ is relatively large, say even $0.05$.

Sample splitting, resampling and related approaches \citep{chernozhukov2018double, su2026decorrelation} provide alternative strategies for bias reduction and obtaining valid inference. However, to ensure reproducibility and transparent implementation, especially for hypothesis testing, the analyst needs to pre-specify the splitting rule or de-randomize the results, which may be cumbersome to perform in a trial analysis. LOO-based methods offer a convenient alternative that bypasses the need to fix a particular partition in the design stage. This feature facilitates their incorporation into a prespecified analysis plan.

Among the LOO-based tests examined, $\hat{\chi}_{\ploo}$ provides the most favorable balance between type-I error calibration and empirical power. In the simulation settings considered, its rejection rates under $H_0$ remain close to the nominal level even when $p$ is appreciable relative to $n$, providing improved calibration, without introducing any additional assumptions,  compared with the OLS-based adjusted test $\hat{\chi}_{\ols}$ of \citet{ye2024covariate} and its degrees-of-freedom corrected version $\hat{\chi}_{\km}$ of \citet{krotka2026finite}. The latter one requires stronger parametric assumptions. By retaining full-sample covariate information, under $H_{1}$, $\hat{\chi}_{\ploo}$ generally achieves higher empirical power than the other LOO-based tests considered here. These findings support $\hat{\chi}_{\ploo}$ as a practical complement to $\hat{\chi}_{\ols}$ and $\hat{\chi}_{\km}$, when $p / n$ is relatively large, even at around $0.05$. In Appendix~\ref{app:cox-hr}, we also extend $\hat{\chi}_{\ploo}$ to the problem of estimating the marginal HR following Section~S2.2 of \citet{ye2024covariate}. Natural directions for future work include extending this approach to adjustments directly using a Cox model without the linearization trick \citep{ye2020robust}, relaxing the non-informative censoring assumption, and generalizing to other natural causal estimands in the context of survival analysis \citep{zhao2026causal, zhao2026towards}. Finally, our work focuses on bias reduction for regression-based adjustment strategies and it is also important to develop analogue methods for inverse-treatment-probability-weighting-based adjustment strategies \citep{rotnitzky2010note, shao2026inverse}.

\section*{Acknowledgments}

Lin Liu is supported by National Key R\&D Program (2025YFA1016700), Natural Science Foundation of China Grant (12471274), and Platform Program of Yunnan Province Grant (202605AF35007).

\singlespacing
\bibliographystyle{plainnat}
\bibliography{\myreferences}

\appendix
\doublespacing

\section{Covariate-Adjusted Point Estimators and Wald Confidence Intervals for Marginal Hazard Ratios}
\label{app:cox-hr}

The LOO-based bias reduction procedures for the covariate-adjusted log-rank test are applicable to estimation and inference for the marginal hazard ratio (HR) based on the Cox proportional hazards model. Specifically, we first obtain the unadjusted HR estimate using the Cox model and compute the corresponding derived outcomes which are used to fit the OLS- and LOO-based adjustments. We incorporate these adjustment terms into the Cox score equation, and then solve it to obtain the adjusted estimators. We then estimate their variances to construct Wald CIs. The details are provided as follows.

Suppose that the marginal hazards satisfy $\lambda^{(1)} (t) = e^{\theta_{0}} \lambda^{(0)} (t)$. Since $\hat{\chi}_{\ploo}$ has better finite-sample performance than the other LOO-based adjusted tests, we extend the partial LOO strategy to estimate the marginal HR $\lambda_{0} := e^{\theta_0}$, following Section~S2.2 of \citet{ye2024covariate}. We start with the Cox partial score normalized by $n$
\begin{equation*}
\hat U_{\lr}(\theta)
= \frac{1}{n}\sum_{i=1}^n \int_0^\tau
\Big( A_i-\frac{e^\theta\bar Y_1(t)}{\bar Y_0(t)+e^\theta\bar Y_1(t)} \Big) \diff N_i(t),
\end{equation*}
where at-risk treatment subjects are weighted by $e^\theta$. The log-rank null hypothesis $H_0$ is a special case of the Cox proportional hazards model with $\theta_0=0$, hence the treatment proportion becomes $\bar Y_1(t)/\bar Y(t)$ and $\hat U_{\lr}(0)$ reduces to
the log-rank statistic in \eqref{eq:main-ulr}. We solve $\hat U_{\lr}(\hat\theta_{\lr})=0$ and compute the derived outcomes at $\hat\theta_{\lr}$, where for $a\in\{0,1\}$,
\begin{align*}
O_{i,a}(\theta)
&= \int_0^\tau\frac{e^{(1-a)\theta}\bar Y_{1-a}(t)}{\bar Y_0(t)+e^\theta\bar Y_1(t)}
\Big(\diff N_i(t)-\frac{Y_i(t)e^{a\theta}\diff\bar N(t)}{\bar Y_0(t)+e^\theta\bar Y_1(t)}\Big).
\end{align*}
For any $\theta$, the Cox score admits the same decomposition as the log-rank statistic in \eqref{eq:main-ulr-decomposition},
\begin{equation*}
\hat U_{\lr}(\theta)
= \frac{1}{n}\sum_{i=1}^n
\Big\{A_i O_{i,1}(\theta)-(1-A_i)O_{i,0}(\theta)\Big\}.
\end{equation*}
We extend the adjustment in \eqref{eq:main-uploo} to the Cox score. First, we define $\beta_{a} (\theta_{0})$ just as $\beta_{a}$ as in Section~\ref{sec:review}, except that $O_{a}$ is replaced by $O_{a} (\theta)$. We compute $\hat{\beta}_{a, \ploo}^{-i} (\hat{\theta}_{\lr})$ as in \eqref{eq:ploo-beta} with $O_{j, a}$ replaced by $O_{j, a}(\hat\theta_{\lr})$. We then define $\hat\theta_{\ploo}$ as the solution to $\hat U_{\ploo} (\hat\theta_{\ploo}) = 0$, where
\begin{align*}
\hat U_{\ploo}(\theta)
= \hat U_{\lr}(\theta)+ \frac{1}{n}\sum_{i=1}^n(\pi-A_i)X_i^\top
\Big\{
\hat\beta_{1,\ploo}^{-i}(\hat\theta_{\lr})+ \hat\beta_{0,\ploo}^{-i}(\hat\theta_{\lr})
\Big\}.
\end{align*}
We then solve $\hat U_{\ploo}(\hat\theta_{\ploo})=0$ to estimate the log HR. Since the adjustment is fixed at $\hat\theta_{\lr}$, $\hat U_{\ploo}(\theta)$ and $\hat U_{\lr}(\theta)$ have the same derivative with respect to $\theta$. It follows that
\begin{align*}
g(\theta) &: = -\frac{\partial\hat U_{\ploo}(\theta)}{\partial\theta} = -\frac{\partial\hat U_{\lr}(\theta)}{\partial\theta} \\
& = \int_0^\tau \frac{e^\theta\bar Y_1(t)\bar Y_0(t)} {\{\bar Y_0(t)+e^\theta\bar Y_1(t)\}^{2}} \diff\bar N(t),
\end{align*}
which is the observed Fisher information divided by
$n$ for the Cox proportional hazards model. Specifically, at $\theta=0$, we have
\begin{equation*}
g(0) = \int_0^\tau \frac{\bar Y_1(t)\bar Y_0(t)}{\bar Y(t)^2} \diff\bar N(t) = \hat\sigma_{\lr}^{2},
\end{equation*}
which is the variance estimator of $\sqrt{n}\hat U_{\lr}$ in \eqref{eq:main-vlr}. We denote the corresponding estimator of the marginal HR as $\hat{\lambda}_{\ploo}$. Again, $\hat{\lambda}_{\ploo}$ differs from $\hat{\lambda}_{\ols}$ proposed in \citet{ye2022inference} only in how $\beta_{a} (\theta)$ is estimated.

In the following, we abuse notation and let $O_{i, A_i} = O_{i, A_{i}} (\hat{\theta}_{\lr})$. A first-order expansion of the adjusted score equation gives
\begin{equation*}
0 = \hat U_{\ploo}(\hat\theta_{\ploo}) = \hat U_{\ploo}(\theta_0) - \{g(\hat\theta_{\ploo})+o_P(1)\} (\hat\theta_{\ploo}-\theta_0).
\end{equation*}
We then approximate $\hat\theta_{\ploo}-\theta_0$ by $\hat U_{\ploo}(\theta_0)/g(\hat\theta_{\ploo})$. So the estimated variance of $\hat\theta_{\ploo}$ is
\begin{equation*}
\hat{\sigma}^{2}(\hat\theta_{\ploo}) := \frac{\hat\sigma_{\ploo,\mathrm{I}}^{2}+\hat\sigma_{\ploo,\mathrm{II}}^{2}}{n\{g(\hat\theta_{\ploo})\}^{2}},
\end{equation*}
where the two components together estimate the variance of $\sqrt{n}\hat U_{\ploo}(\theta_0)$ and are given by
\begin{align*}
\hat\sigma_{\ploo,\mathrm{I}}^2 & = g(\hat\theta_{\ploo}) - \pi(1-\pi)(n-1) \sum_{1\leq i\ne j\leq n} (1+h_i+h_j+H_{i,j}) H_{i,j} \frac{O_{i,A_i}O_{j,A_j}}{n_{A_i}\{n_{A_j}-\I(A_i=A_j)\}}, \\
\hat\sigma_{\ploo,\mathrm{II}}^2 & =(n-1)\Bigg\{ \frac{1-\pi}{n_1(n_1-1)} \sum_{\substack{1\leq i<j\leq n \\ A_i=A_j=1}} H_{i,j}^{2}(O_{i,A_i}+O_{j,A_j})^{2} + \frac{\pi}{n_0(n_0-1)} \sum_{\substack{1\leq i<j\leq n\\A_i=A_j=0}} H_{i,j}^{2}(O_{i,A_i}+O_{j,A_j})^{2} \Bigg\}.
\end{align*}
The two components in this variance estimator are similar to those proposed for the covariate adjusted log-rank test. We then exponentiate the endpoints of the two-sided $(1 - \alpha) \times 100\%$ Wald CI for $\theta_{0}$ to obtain a two-sided $(1 - \alpha) \times 100\%$ Wald CI for $e^{\theta_{0}}$.

The related constructions of $\hat{\lambda}_{\loo}$ and $\hat{\lambda}_{\cloo}$ can be straightforwardly extended from the constructions of $\hat{\chi}_{\loo}$ and $\hat{\chi}_{\cloo}$, respectively, and hence are omitted. For the intervals based on $\hat{\lambda}_{\loo}$, we compute $\hat{\sigma}_{\loo}^2$ as in Section~\ref{sec:PLOO}, using the Cox derived outcomes evaluated at $\hat{\theta}_{\lr}$. We estimate the variance of $\hat{\theta}_{\loo}$ by $\hat{\sigma}_{\loo}^2/[n\{g(\hat{\theta}_{\loo})\}^2]$.

\section{Derivation of the Oracle Adjusted Log-rank Statistic \texorpdfstring{$\hat{U}_{\ora}$}{} and the Variance Estimator \texorpdfstring{$\hat{\sigma}_{\ora}^{2}$}{}}
\label{app:oracle-derivation}

The oracle test $\hat{\chi}_{\ora}$ uses the unknown population covariance matrix $\Sigma$ instead of $\hat{\Sigma}$, to serve as a theoretical reference. The corresponding regression coefficient estimate and the adjusted log-rank statistic take the following forms respectively:
\begin{align*}
\hat{\beta}_{a, \ora}^{-i} & := \Sigma^{-1} \frac{1}{n} \sum_{j = 1, j \ne i}^{n} \frac{\I (A_{j} = a)}{\pi^{a} (1 - \pi)^{1 - a}} X_{j} O_{j, a}, \\
\hat{U}_{\ora} & := \hat{U}_{\lr} + \frac{1}{n} \sum_{1 \leq i \ne j \leq n} (\pi - A_{i}) H_{i, j}^{\ora} \Big( \frac{A_{j}}{\pi} O_{j, 1} + \frac{1 - A_{j}}{1 - \pi} O_{j, 0} \Big),
\end{align*}
where $H_{i, j}^{\ora} := X_{i}^{\top} \Sigma^{-1} X_{j} / n$. The variance of $\sqrt{n}\hat{U}_{\ora}$ can be expressed as
\begin{equation*}
\begin{aligned}
& \sigma_{\ora}^{2} := \var (\sqrt{n} \hat{U}_{\ora}) \\
& = \sigma_{\lr}^{2} - \frac{\pi(1-\pi)}{n} \bbE \Big[ \sum_{1 \leq i \ne j \leq n} \left(1+\frac{2}{n}+H_{i,j}^{\ora}\right) (O_i^{(1)}+O_i^{(0)}) H_{i,j}^{\ora} (O_j^{(1)}+O_j^{(0)}) \Big] =: \sigma_{\ora, \rm I}^{2} \\
& \quad + \frac{1}{n}\bbE\Big[ \sum_{1 \leq i < j \leq n} (H_{i,j}^{\ora})^2 \Big\{ (1-\pi)(O_i^{(1)}+O_j^{(1)})^2 +\pi(O_i^{(0)}+O_j^{(0)})^2 \Big\} \Big] =: \sigma_{\ora, \rm II}^{2}.
\end{aligned}
\end{equation*}
Unlike $\sigma_{\ploo, \rm I}^{2}$ in \eqref{var ploo}, the oracle variance component $\sigma_{\ora, \rm I}^{2}$ does not involve the individual leverage scores $h_{i}$ and $h_{j}$, because it uses the population covariance matrix $\Sigma$ in place of $\hat{\Sigma}$. These leverage scores arise in $\sigma_{\ploo, \rm I}^{2}$ because $H_{i, j} = X_{i}^{\top} \hat{\Sigma}^{-1} X_{j} / n$ depends on $X_{i}$ and $X_{j}$ both explicitly through the bilinear form and implicitly through the full-sample covariance matrix estimator $\hat{\Sigma}$.

The variance estimator then takes the form $\hat{\sigma}_{\ora}^{2} := \hat{\sigma}_{\ora,\rm I}^{2} + \hat{\sigma}_{\ora,\rm II}^{2}$, where
\begin{align*}
\hat{\sigma}_{\ora,\rm I}^{2} & := \hat{\sigma}_{\lr}^{2} - \frac{\pi(1-\pi)}{n} \sum_{1\leq i\ne j\leq n} (1+H_{i,j}^{\ora}) (O_{i,1}+O_{i,0}) H_{i,j}^{\ora} (O_{j,1}+O_{j,0}) \text{ and} \\
\hat{\sigma}_{\ora,\rm II}^{2} &:= \frac{1}{n} \sum_{1\leq i<j\leq n} (H_{i,j}^{\ora})^2 \Big\{ (1-\pi)(O_{i,1}+O_{j,1})^2 +\pi(O_{i,0}+O_{j,0})^2 \Big\},
\end{align*}
respectively, estimate $\sigma_{\ora, \rm I}^{2}$ and $\sigma_{\ora, \rm II}^{2}$. When estimating $\sigma_{\ora, \rm I}^{2}$, we did not include the term with a factor of $2 / n$ because it is negligible compared to other components in $\sigma_{\ora}^{2}$.

\section{Additional Results of Simulation Studies}
\label{app:sim}

In this section, we present supplementary simulation results. Unless otherwise stated, the data-generating processes follow those described in Section~\ref{sec:simulations}.

\subsection{Alternative studentization for \texorpdfstring{$\hat{\chi}_{\ols}$}{}}
\label{app:ols-studentization}

For each CRE setting and hypothesis, let $\hat\sigma_{\mathrm{mc}}^2$ denote the Monte Carlo variance of $\sqrt{n} \hat{U}_{\ols}$ across 10000 repetitions. The two additional columns in Table~\ref{tab:ols-ploo-studentization} retain $\hat U_{\ols}$ but replace only its variance by $\hat\sigma_{\ploo}^2$ or $\hat\sigma_{\mathrm{mc}}^2$, with $\hat\chi_{\ploo}$ included for comparison. We can see that replacing $\hat{\sigma}_{\ols}$ by $\hat{\sigma}_{\ploo}$ indeed makes $\hat{\chi}_{\ols}$ better calibrated. However, when $p$ is large, e.g. $p = 25$, there is still a pronounced difference compared to using $\hat{\sigma}_{\rm mc}$, even under $H_{0}$ and $\pi = 1 / 2$, in which case the recommended test $\hat{\chi}_{\ploo}$ is still closer to the ``oracle'' OLS-based adjusted test using the Monte Carlo standard deviation $\hat{\sigma}_{\rm mc}$. Let $\tilde{U}_{\ols}$ denote the oracle version of $\hat{U}_{\ols}$ obtained by replacing $\hat{\beta}_{a,\ols}$ with the population regression coefficients $\beta_a$, for $a\in\{0,1\}$. The prediction-unbiasedness property of OLS \citep{guo2023generalized,alene2026use} suggests that, as $p$ approaches $n$, $\hat{U}_{\ols}$ may become closer to the unadjusted statistic $\hat{U}_{\lr}$ than to $\tilde{U}_{\ols}$. In this regime, the actual variance of $\hat{U}_{\ols}$ may exceed the oracle variance underlying $\hat{\sigma}_{\ploo}^{2}$. We conjecture that this discrepancy helps explain why replacing the original denominator of $\hat{\chi}_{\ols}$ with $\hat{\sigma}_{\ploo}$ reduces, but does not fully eliminate, its type-I error inflation relative to $\hat{\chi}_{\ploo}$.

\begin{table}[!htb]
\centering\small
\caption{Empirical rejection rates (\%) under CRE with alternative studentization.}
\label{tab:ols-ploo-studentization}
\setlength{\tabcolsep}{4pt}
\renewcommand{\arraystretch}{1.10}

\newcommand{\studentizationheader}{%
\multicolumn{1}{@{}c}{\makecell[c]{$p$}}
& \multicolumn{1}{c}{\makecell[c]{$\hat\chi_{\ols}$}}
& \multicolumn{1}{c}{\makecell[c]{$\hat\chi_{\ols}$\\with $\hat\sigma_{\ploo}$}}
& \multicolumn{1}{c}{\makecell[c]{$\hat\chi_{\ols}$\\with $\hat\sigma_{\mathrm{mc}}$}}
& \multicolumn{1}{c}{\makecell[c]{$\hat\chi_{\ploo}$}}
& & \multicolumn{1}{c}{\makecell[c]{$p$}}
& \multicolumn{1}{c}{\makecell[c]{$\hat\chi_{\ols}$}}
& \multicolumn{1}{c}{\makecell[c]{$\hat\chi_{\ols}$\\with $\hat\sigma_{\ploo}$}}
& \multicolumn{1}{c}{\makecell[c]{$\hat\chi_{\ols}$\\with $\hat\sigma_{\mathrm{mc}}$}}
& \multicolumn{1}{c@{}}{\makecell[c]{$\hat\chi_{\ploo}$}}%
}

\begin{tabular}{@{}rrrrr p{1em} rrrrr@{}}
\toprule
\multicolumn{5}{c}{Allocation ratio $1{:}1$, $H_0$ true}
& & \multicolumn{5}{c}{Allocation ratio $1{:}1$, $H_1$ true} \\
\cmidrule(lr){1-5}\cmidrule(lr){7-11}
\studentizationheader \\
\cmidrule(lr){1-5}\cmidrule(lr){7-11}
5  & 3.27  & 2.74 & 2.43 & 2.60
& & 5  & 26.52 & 23.67 & 22.82 & 23.33 \\
8  & 4.01  & 2.79 & 2.45 & 2.58
& & 8  & 30.41 & 25.80 & 24.69 & 25.27 \\
10 & 4.31  & 2.74 & 2.51 & 2.56
& & 10 & 33.94 & 27.44 & 25.92 & 26.85 \\
15 & 6.10  & 3.14 & 2.51 & 2.53
& & 15 & 45.93 & 34.74 & 31.71 & 33.36 \\
20 & 8.47  & 3.52 & 2.43 & 2.50
& & 20 & 50.15 & 33.90 & 29.15 & 31.96 \\
25 & 12.39 & 4.25 & 2.71 & 2.65
& & 25 & 54.58 & 33.41 & 26.46 & 31.14 \\
\midrule
\multicolumn{5}{c}{Allocation ratio $2{:}1$, $H_0$ true}
& & \multicolumn{5}{c}{Allocation ratio $2{:}1$, $H_1$ true} \\
\cmidrule(lr){1-5}\cmidrule(lr){7-11}
\studentizationheader \\
\cmidrule(lr){1-5}\cmidrule(lr){7-11}
5  & 4.19  & 2.89 & 2.30 & 2.78
& & 5  & 27.76 & 22.56 & 21.27 & 22.23 \\
8  & 5.46  & 3.13 & 2.53 & 2.76
& & 8  & 33.66 & 25.09 & 22.83 & 23.98 \\
10 & 6.73  & 3.21 & 2.48 & 2.69
& & 10 & 38.73 & 26.40 & 23.93 & 25.29 \\
15 & 11.02 & 3.74 & 2.72 & 2.89
& & 15 & 52.55 & 31.71 & 26.10 & 29.52 \\
20 & 17.82 & 5.11 & 2.66 & 2.79
& & 20 & 59.66 & 31.19 & 20.78 & 27.68 \\
25 & 23.10 & 8.68 & 2.89 & 2.67
& & 25 & 65.05 & 32.70 & 13.95 & 26.40 \\
\bottomrule
\end{tabular}
\end{table}

\subsection{Simulation setting 2}
\label{app:cre-car}

We first describe \textbf{simulation setting 2} in details. Specifically, entry times, covariates, replications, and administrative censoring are the same as those in \textbf{simulation setting 1}. Apart from CRE, we also consider stratified randomization. We generate exponentially distributed event times with conditional hazard $\lambda(A_i, W_i) = \frac{\log 2}{12} \exp \Big\{ 0.4 \sum_{j = 1}^{15} W_{i,j} + \log(\lambda) \cdot A_i \Big\}$. We set the HR, denoted by $\lambda$, as $\lambda=1$ under $H_0$ and $\lambda=e^{-0.5}$ under $H_1$. Stratified randomization samples 50 subjects from each standard-normal tertile of $W_{i,1}$ with the other coordinates independently drawn from the standard Gaussian and perform CRE within each stratum. We consider $\pi \in \{1 / 2, 2 / 3\}$. For all three designs, we consider $p\in\{5,8,10,15,20,25\}$. With $\pi=2/3$, each stratum has 34 treated subjects and 16 control subjects. 

Under stratified randomization, we first describe how LOO-based tests are constructed. Let $S_i$ denote the stratum of subject $i$, and let $n_s$ be the sample size in stratum $s$ for $s = 1, \cdots, K$. We compute $O_{i,a}$ from the risk sets in stratum $S_i$. For \(\hat{\chi}_{\mathrm{ploo}}\), we center \(X_i\) within strata and pool observations across strata to estimate the regression coefficients by partial LOO and construct \(\hat{\phi}_{i,\mathrm{ploo}}\). For $\hat{\chi}_{\ploo}$, we center $X_i$ within strata and compute the partial LOO regression coefficient fits within each stratum to form the corresponding $\hat{\phi}_{i, \ploo}$. The PLOO adjusted log-rank statistic is
\begin{align*}
\sqrt{n} \hat{U}_{\ploo} := \frac{1}{\sqrt{n}} \sum_{s = 1}^{K} \sum_{i: S_{i} = s} \hat{\phi}_{i, \ploo}.
\end{align*}
For variance estimation, define
\begin{align*}
\hat{\sigma}_{\lr, s}^{2} = \frac{1}{n_{s}} \sum_{i: S_i = s} \int_0^\tau \frac{\bar{Y}_{1,s}(t) \bar{Y}_{0,s}(t)}{\bar{Y}_s(t)^2} \diff N_i(t),
\end{align*}
where $\bar{Y}_{a, s} (t)$ is the at-risk average of $Y$ for subjects in treatment arm $a$ and stratum $s$, and $\bar{Y}_{s} (t) := \bar{Y}_{0, s} (t) + \bar{Y}_{1, s} (t)$. We also let
\begin{align*}
H_{i, j} := \frac{1}{n} X_{i}^{\top} \left( \frac{1}{n} \sum_{s = 1}^{K} \sum_{\ell: S_\ell = s} X_\ell X_\ell^\top \right)^{-1} X_j, \qquad h_{i} := H_{i, i}.
\end{align*}
The variance estimate for the standard log-rank statistic is then $\hat{\sigma}_{\lr}^{2} := \sum_{s = 1}^{K} n_{s} \hat{\sigma}_{\lr,s}^{2} / n$. For the variance of $\sqrt{n} \hat{U}_{\ploo}$, we use $\hat{\sigma}_{\ploo}^{2} = \hat{\sigma}_{\ploo, \mathrm{I}}^{2} + \hat{\sigma}_{\ploo, \mathrm{II}}^{2}$, where
\begin{align*}
\hat{\sigma}_{\ploo, \mathrm{I}}^{2} & = \hat{\sigma}_{\lr}^{2} - \frac{\pi (1 - \pi)}{n} \sum_{1 \le i \ne j \le n} (1 + h_{i} + h_{j} + H_{i, j}) (O_{i, 1} + O_{i, 0}) H_{i, j} (O_{j, 1} + O_{j, 0}), \\
\hat{\sigma}_{\ploo, \mathrm{II}}^{2} & = \frac{1}{n} \sum_{1 \le i < j \le n} H_{i, j}^{2} \Big\{ (1 - \pi) (O_{i, 1} + O_{j, 1})^{2} + \pi (O_{i, 0} + O_{j, 0})^{2} \Big\}.
\end{align*}
Other LOO-based adjusted log-rank tests can be constructed analogously.

Under $H_0$, Table~\ref{tab:simulation-cre} shows that $\hat{\chi}_{\cloo}$ and $\hat{\chi}_{\ploo}$ remain close to the nominal level. The degrees-of-freedom corrected test $\hat{\chi}_{\km}$ exhibits increasing type-I error inflation, particularly when $\pi = 1 / 2$. Under $H_1$, the empirical power generally increases as more prognostic covariates are included and decreases when more nonprognostic covariates are added. Among the LOO-based tests, $\hat{\chi}_{\ploo}$ retains the highest power. $\hat{\chi}_{\loo}$ loses substantial power at larger $p$.

We next present simulation results under stratified randomization, with CRE used within each stratum, in Table~\ref{tab:simulation-car}. Both $\hat{\chi}_{\cloo}$ and $\hat{\chi}_{\ploo}$ maintain type-I error rates close to the nominal level. $\hat{\chi}_{\ploo}$ generally has higher power than $\hat{\chi}_{\cloo}$, and even $\hat{\chi}_{\km}$.

 
\begin{table}[!htb]
\centering\small
\caption{Empirical rejection rates of the standard log-rank test and various
adjusted log-rank tests. Each setting uses $n = 150$ and
$\pi \in \{1 / 2, 2 / 3\}$ under stratified randomization.}
\label{tab:simulation-car}
\setlength{\tabcolsep}{2pt}
\renewcommand{\arraystretch}{1.04}
\begin{tabular}{@{}*{8}{r}@{\hspace{12pt}}*{8}{r}@{}}
\toprule
\multicolumn{8}{c}{Allocation ratio $1{:}1$, $H_0$ true}
& \multicolumn{8}{c}{Allocation ratio $1{:}1$, $H_1$ true} \\
\cmidrule(lr){1-8}\cmidrule(lr){9-16}
$p$ & $\hat{\chi}_{\lr}$ & $\hat{\chi}_{\mathrm{ols}}$
& $\hat{\chi}_{\mathrm{dof}}$ & $\hat{\chi}_{\mathrm{loo}}$
& $\hat{\chi}_{\mathrm{cloo}}$ & $\hat{\chi}_{\mathrm{ploo}}$
& $\hat{\chi}_{\mathrm{oracle}}$
& $p$ & $\hat{\chi}_{\lr}$ & $\hat{\chi}_{\mathrm{ols}}$
& $\hat{\chi}_{\mathrm{dof}}$ & $\hat{\chi}_{\mathrm{loo}}$
& $\hat{\chi}_{\mathrm{cloo}}$ & $\hat{\chi}_{\mathrm{ploo}}$
& $\hat{\chi}_{\mathrm{oracle}}$ \\
\cmidrule(lr){1-8}\cmidrule(lr){9-16}
5  & \multirow{6}{*}{2.53} & 3.05 & 2.62 & 2.82 & 2.65 & 2.64 & 2.57
& 5  & \multirow{6}{*}{30.61} & 35.91 & 32.92 & 34.13 & 33.38 & 33.54 & 33.23 \\
8  & & 3.24 & 2.43 & 2.68 & 2.54 & 2.48 & 2.53
& 8  & & 40.92 & 35.91 & 37.06 & 36.07 & 36.27 & 35.93 \\
10 & & 3.42 & 2.56 & 2.70 & 2.61 & 2.61 & 2.51
& 10 & & 44.21 & 38.49 & 39.73 & 38.87 & 39.20 & 37.92 \\
15 & & 4.08 & 2.56 & 2.74 & 2.47 & 2.49 & 2.50
& 15 & & 56.86 & 47.93 & 48.61 & 48.23 & 49.10 & 44.69 \\
20 & & 5.02 & 2.51 & 2.54 & 2.28 & 2.36 & 2.51
& 20 & & 58.43 & 46.20 & 46.28 & 46.64 & 47.48 & 42.62 \\
25 & & 6.27 & 2.72 & 2.56 & 2.24 & 2.43 & 2.50
& 25 & & 59.95 & 45.25 & 43.87 & 45.02 & 46.27 & 40.75 \\
\midrule
\multicolumn{8}{c}{Allocation ratio $2{:}1$, $H_0$ true}
& \multicolumn{8}{c}{Allocation ratio $2{:}1$, $H_1$ true} \\
\cmidrule(lr){1-8}\cmidrule(lr){9-16}
$p$ & $\hat{\chi}_{\lr}$ & $\hat{\chi}_{\mathrm{ols}}$
& $\hat{\chi}_{\mathrm{dof}}$ & $\hat{\chi}_{\mathrm{loo}}$
& $\hat{\chi}_{\mathrm{cloo}}$ & $\hat{\chi}_{\mathrm{ploo}}$
& $\hat{\chi}_{\mathrm{oracle}}$
& $p$ & $\hat{\chi}_{\lr}$& $\hat{\chi}_{\mathrm{ols}}$
& $\hat{\chi}_{\mathrm{dof}}$ & $\hat{\chi}_{\mathrm{loo}}$
& $\hat{\chi}_{\mathrm{cloo}}$ & $\hat{\chi}_{\mathrm{ploo}}$
& $\hat{\chi}_{\mathrm{oracle}}$ \\
\cmidrule(lr){1-8}\cmidrule(lr){9-16}
5  & \multirow{6}{*}{2.57} & 3.50  & 2.64 & 2.74 & 2.80 & 2.82 & 2.65
& 5  & \multirow{6}{*}{28.24} & 34.07 & 29.91 & 30.07 & 30.22 & 30.39 & 30.01 \\
8  & & 4.28  & 2.88 & 2.86 & 2.82 & 2.84 & 2.74
& 8  & & 39.70 & 32.25 & 32.07 & 32.36 & 32.53 & 31.33 \\
10 & & 4.80  & 3.03 & 3.01 & 2.80 & 2.77 & 2.73
& 10 & & 44.04 & 35.19 & 33.79 & 34.52 & 35.26 & 33.44 \\
15 & & 6.77  & 3.64 & 2.95 & 2.79 & 2.88 & 2.62
& 15 & & 57.87 & 43.69 & 38.92 & 40.29 & 41.44 & 37.92 \\
20 & & 9.65  & 4.62 & 2.76 & 2.70 & 2.78 & 2.52
& 20 & & 61.85 & 44.03 & 35.29 & 37.33 & 39.57 & 35.02 \\
25 & & 14.49 & 7.06 & 3.02 & 2.88 & 2.83 & 2.45
& 25 & & 67.01 & 46.40 & 31.19 & 34.50 & 37.88 & 33.15 \\
\bottomrule
\end{tabular}
\end{table}

\begin{table}[!htb]
\centering\small
\caption{Empirical rejection rates of the standard log-rank test and various adjusted log-rank tests. Each setting uses $n = 100$ and $\pi \in \{1 / 2, 2 / 3\}$ under CRE.}
\label{tab:simulation-cre}
\setlength{\tabcolsep}{2pt}
\renewcommand{\arraystretch}{1.04}
\begin{tabular}{@{}*{8}{r}@{\hspace{12pt}}*{8}{r}@{}}
\toprule
\multicolumn{8}{c}{Allocation ratio $1{:}1$, $H_0$ true}
&
\multicolumn{8}{c}{Allocation ratio $1{:}1$, $H_1$ true} \\
\cmidrule(lr){1-8}\cmidrule(lr){9-16}
$p$
& $\hat{\chi}_{\mathrm{unadj}}$
& $\hat{\chi}_{\mathrm{ols}}$
& $\hat{\chi}_{\mathrm{dof}}$
& $\hat{\chi}_{\mathrm{loo}}$
& $\hat{\chi}_{\mathrm{cloo}}$
& $\hat{\chi}_{\mathrm{ploo}}$
& $\hat{\chi}_{\mathrm{oracle}}$
& $p$
& $\hat{\chi}_{\mathrm{unadj}}$
& $\hat{\chi}_{\mathrm{ols}}$
& $\hat{\chi}_{\mathrm{dof}}$
& $\hat{\chi}_{\mathrm{loo}}$
& $\hat{\chi}_{\mathrm{cloo}}$
& $\hat{\chi}_{\mathrm{ploo}}$
& $\hat{\chi}_{\mathrm{oracle}}$ \\
\cmidrule(lr){1-8}\cmidrule(lr){9-16}
5  & \multirow{6}{*}{2.49}
& 3.27 & 2.50 & 2.80 & 2.60 & 2.60 & 2.48
& 5  & \multirow{6}{*}{21.03}
& 26.52 & 22.66 & 24.40 & 23.39 & 23.33 & 23.14 \\
8  & & 4.01 & 2.49 & 2.78 & 2.57 & 2.58 & 2.39
& 8  & & 30.41 & 24.32 & 25.81 & 24.76 & 25.27 & 24.49 \\
10 & & 4.31 & 2.66 & 2.77 & 2.52 & 2.56 & 2.51
& 10 & & 33.94 & 25.95 & 27.01 & 26.51 & 26.85 & 25.26 \\
15 & & 6.10 & 3.10 & 3.00 & 2.61 & 2.53 & 2.64
& 15 & & 45.93 & 32.62 & 32.72 & 32.51 & 33.36 & 29.22 \\
20 & & 8.47 & 3.48 & 2.97 & 2.68 & 2.50 & 2.62
& 20 & & 50.15 & 31.95 & 30.05 & 30.94 & 31.96 & 27.55 \\
25 & & 12.39 & 5.05 & 3.03 & 2.71 & 2.65 & 2.69
& 25 & & 54.58 & 32.99 & 27.31 & 29.18 & 31.14 & 26.22 \\
\midrule
\multicolumn{8}{c}{Allocation ratio $2{:}1$, $H_0$ true}
&
\multicolumn{8}{c}{Allocation ratio $2{:}1$, $H_1$ true} \\
\cmidrule(lr){1-8}\cmidrule(lr){9-16}
$p$
& $\hat{\chi}_{\mathrm{unadj}}$
& $\hat{\chi}_{\mathrm{ols}}$
& $\hat{\chi}_{\mathrm{dof}}$
& $\hat{\chi}_{\mathrm{loo}}$
& $\hat{\chi}_{\mathrm{cloo}}$
& $\hat{\chi}_{\mathrm{ploo}}$
& $\hat{\chi}_{\mathrm{oracle}}$
& $p$
& $\hat{\chi}_{\mathrm{unadj}}$
& $\hat{\chi}_{\mathrm{ols}}$
& $\hat{\chi}_{\mathrm{dof}}$
& $\hat{\chi}_{\mathrm{loo}}$
& $\hat{\chi}_{\mathrm{cloo}}$
& $\hat{\chi}_{\mathrm{ploo}}$
& $\hat{\chi}_{\mathrm{oracle}}$ \\
\cmidrule(lr){1-8}\cmidrule(lr){9-16}
5  & \multirow{6}{*}{2.87}
& 4.19 & 2.68 & 3.02 & 2.70 & 2.78 & 2.72
& 5  & \multirow{6}{*}{21.06}
& 27.76 & 21.51 & 22.18 & 21.90 & 22.23 & 21.78 \\
8  & & 5.46 & 2.95 & 2.94 & 2.57 & 2.76 & 2.69
& 8  & & 33.66 & 24.72 & 23.75 & 23.34 & 23.98 & 22.90 \\
10 & & 6.73 & 3.30 & 2.90 & 2.57 & 2.69 & 2.63
& 10 & & 38.73 & 26.49 & 24.28 & 24.29 & 25.29 & 23.83 \\
15 & & 11.02 & 5.29 & 2.89 & 2.61 & 2.89 & 2.35
& 15 & & 52.55 & 33.86 & 26.62 & 27.39 & 29.52 & 25.80 \\
20 & & 17.82 & 7.80 & 3.06 & 2.53 & 2.79 & 2.40
& 20 & & 59.66 & 35.68 & 21.78 & 24.34 & 27.68 & 23.52 \\
25 & & 23.10 & 8.57 & 3.59 & 2.35 & 2.67 & 2.51
& 25 & & 65.05 & 33.04 & 16.23 & 21.83 & 26.40 & 21.92 \\
\bottomrule
\end{tabular}
\end{table}

\subsection{Simulation results with fixed \texorpdfstring{$p$}{} and varying \texorpdfstring{$n$}{}}
\label{app:sample-size}

\begin{figure}[!htb]
\centering
\includegraphics[width=.97\linewidth]{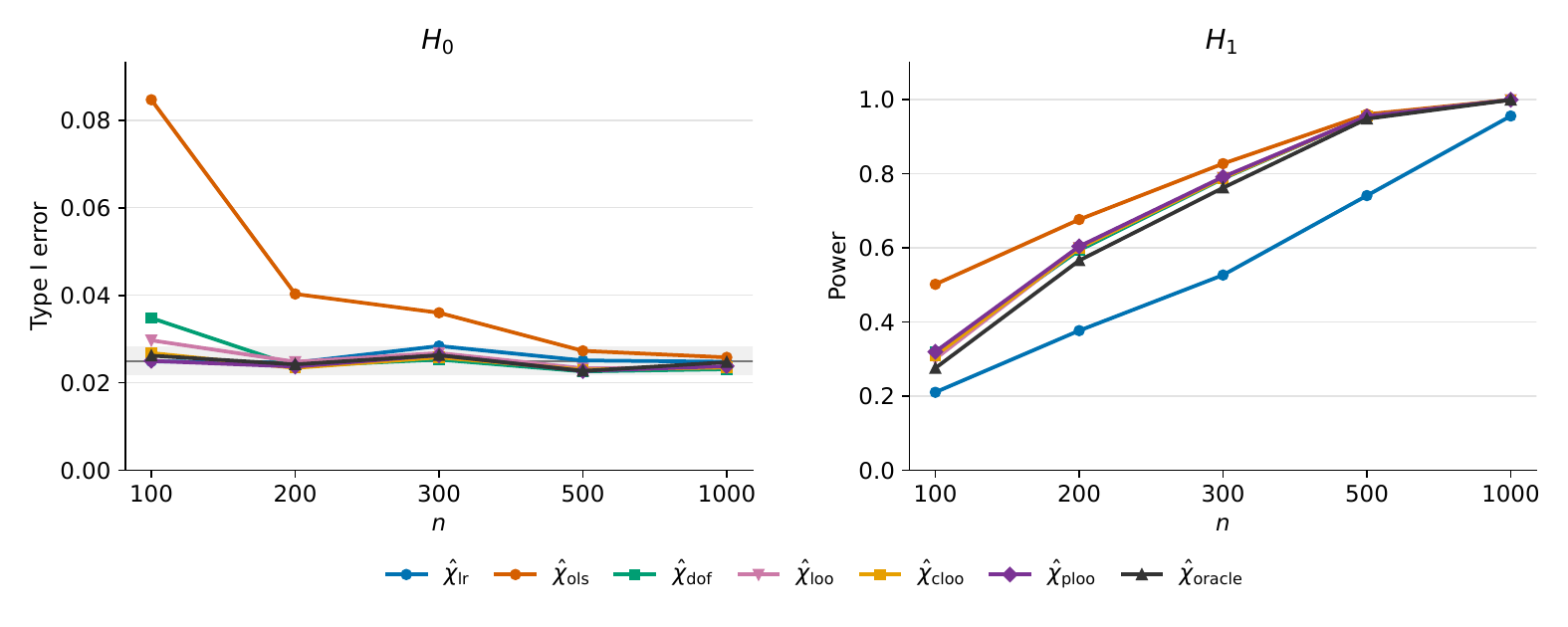}
\caption{Comparisons with fixed $p$ and varying $n$ under CRE.}
\label{fig:signal15-sample-size}
\end{figure}

We fix $p = 20$ under CRE with $\pi = 1 / 2$ and increase $n$, retaining the covariate distribution, event model, and censoring scheme of the main CRE experiment. Figure~\ref{fig:signal15-sample-size} shows that the type-I error rates of the LOO-based tests approach the nominal level as $n$ grows. Their power increases, while the power differences among the three tests diminish.

\subsection{Additional results for simulation setting 1}
\label{app:setting1-additional}

\begin{figure}[!htb]
    \centering
    \includegraphics[width=.97\linewidth]{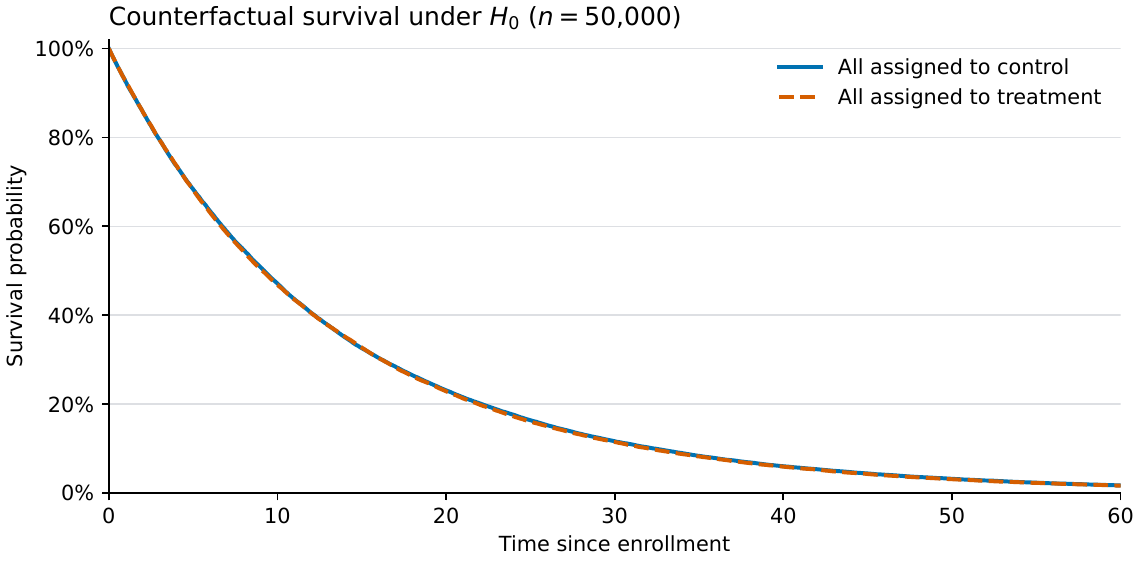}
    \caption{Counterfactual survival curves under $H_0$.}
    \label{fig:setting1-survival}
\end{figure}

Tables~\ref{tab:setting1-stratified}
report empirical rejection rates under stratified randomization with $\pi\in\{1/2,2/3\}$, respectively. Figure~\ref{fig:setting1-survival} shows the empirical survival curves under $H_0$ when the same sample of 50,000 subjects is assigned entirely to control or entirely to treatment, confirming that the simulation is indeed generated under $H_{0}$.

\begin{table}[!htb]
\centering\small
\caption{Empirical rejection rates (\%) under stratified randomization in
simulation setting~1.
Each allocation ratio uses $n=150$ (105 events).
Rates are computed over replications with a defined test statistic.}
\label{tab:setting1-stratified}
\setlength{\tabcolsep}{2pt}
\renewcommand{\arraystretch}{1.04}
\begin{tabular}{@{}*{8}{r}@{\hspace{12pt}}*{8}{r}@{}}
\toprule
\multicolumn{8}{c}{Allocation ratio $1{:}1$, $H_0$ true}
& \multicolumn{8}{c}{Allocation ratio $1{:}1$, $H_1$ true} \\
\cmidrule(lr){1-8}\cmidrule(lr){9-16}
$p$ & $\hat{\chi}_{\mathrm{unadj}}$ & $\hat{\chi}_{\mathrm{ols}}$
& $\hat{\chi}_{\mathrm{dof}}$ & $\hat{\chi}_{\mathrm{loo}}$
& $\hat{\chi}_{\mathrm{cloo}}$ & $\hat{\chi}_{\mathrm{ploo}}$
& $\hat{\chi}_{\mathrm{oracle}}$
& $p$ & $\hat{\chi}_{\mathrm{unadj}}$ & $\hat{\chi}_{\mathrm{ols}}$
& $\hat{\chi}_{\mathrm{dof}}$ & $\hat{\chi}_{\mathrm{loo}}$
& $\hat{\chi}_{\mathrm{cloo}}$ & $\hat{\chi}_{\mathrm{ploo}}$
& $\hat{\chi}_{\mathrm{oracle}}$ \\
\cmidrule(lr){1-8}\cmidrule(lr){9-16}
5  & \multirow{6}{*}{2.51} & 3.00 & 2.29 & 2.68 & 2.42 & 2.43 & 2.39
   & 5  & \multirow{6}{*}{69.99} & 77.53 & 74.78 & 76.22 & 75.15 & 75.38 & 74.92 \\
8  & & 3.34 & 2.32 & 2.66 & 2.58 & 2.47 & 2.41
   & 8  & & 82.93 & 79.33 & 80.71 & 80.04 & 80.32 & 79.12 \\
10 & & 3.40 & 2.28 & 2.59 & 2.41 & 2.38 & 2.28
   & 10 & & 86.78 & 82.82 & 83.97 & 83.34 & 83.72 & 82.07 \\
15 & & 3.87 & 2.29 & 2.51 & 2.34 & 2.43 & 2.35
   & 15 & & 94.61 & 91.15 & 92.02 & 91.80 & 91.97 & 89.45 \\
20 & & 4.90 & 2.51 & 2.70 & 2.39 & 2.45 & 2.43
   & 20 & & 94.68 & 89.86 & 90.64 & 90.61 & 91.20 & 87.71 \\
25 & & 5.98 & 2.71 & 2.72 & 2.38 & 2.41 & 2.51
   & 25 & & 94.85 & 88.13 & 88.84 & 89.29 & 90.25 & 85.85 \\
\midrule
\multicolumn{8}{c}{Allocation ratio $2{:}1$, $H_0$ true}
& \multicolumn{8}{c}{Allocation ratio $2{:}1$, $H_1$ true} \\
\cmidrule(lr){1-8}\cmidrule(lr){9-16}
$p$ & $\hat{\chi}_{\mathrm{unadj}}$ & $\hat{\chi}_{\mathrm{ols}}$
& $\hat{\chi}_{\mathrm{dof}}$ & $\hat{\chi}_{\mathrm{loo}}$
& $\hat{\chi}_{\mathrm{cloo}}$ & $\hat{\chi}_{\mathrm{ploo}}$
& $\hat{\chi}_{\mathrm{oracle}}$
& $p$ & $\hat{\chi}_{\mathrm{unadj}}$ & $\hat{\chi}_{\mathrm{ols}}$
& $\hat{\chi}_{\mathrm{dof}}$ & $\hat{\chi}_{\mathrm{loo}}$
& $\hat{\chi}_{\mathrm{cloo}}$ & $\hat{\chi}_{\mathrm{ploo}}$
& $\hat{\chi}_{\mathrm{oracle}}$ \\
\cmidrule(lr){1-8}\cmidrule(lr){9-16}
5  & \multirow{6}{*}{2.72} & 3.99 & 2.79 & 2.94 & 2.83 & 2.84 & 2.87
   & 5  & \multirow{6}{*}{66.76} & 75.37 & 70.62 & 71.63 & 70.88 & 71.30 & 70.57 \\
8  & & 4.66 & 3.06 & 3.04 & 2.89 & 2.95 & 2.84
   & 8  & & 80.73 & 74.58 & 75.06 & 74.94 & 75.55 & 74.13 \\
10 & & 5.21 & 3.11 & 3.12 & 2.90 & 2.97 & 2.83
   & 10 & & 84.73 & 77.71 & 77.55 & 77.48 & 78.43 & 76.71 \\
15 & & 7.04 & 3.35 & 2.84 & 2.86 & 2.90 & 2.75
   & 15 & & 93.84 & 87.44 & 86.16 & 86.00 & 87.42 & 83.98 \\
20 & & 10.06 & 4.70 & 2.96 & 2.46 & 2.75 & 2.68
   & 20 & & 94.33 & 85.62 & 82.49 & 83.05 & 85.62 & 80.96 \\
25 & & 14.96 & 6.73 & 2.91 & 2.40 & 2.73 & 2.54
   & 25 & & 94.56 & 83.32 & 75.94 & 79.67 & 83.41 & 77.32 \\
\bottomrule
\end{tabular}
\end{table}

\subsection{Additional results for the real data analysis}
\label{app:actg175}

We first compare didanosine and zidovudine among the 434 ACTG175 participants with more than 52 weeks of prior antiretroviral therapy. There were 56 events among the 221 participants who received didanosine and 92 events among the 213 who received zidovudine. We consider three nested sets of adjusted covariates. At $p = 5$, this set includes baseline CD4 and CD8 counts, prior antiretroviral treatment duration, Karnofsky score, and symptomatic status. At $p = 8$, this set adds age, weight, and sex. At $p = 14$, we further expand this set with indicators for hemophilia, homosexual activity, history of intravenous drug use, race, prior non-zidovudine therapy, and zidovudine use in the 30 days before treatment initiation. Table~\ref{tab:actg175-z3-appendix} reports the results of various log-rank tests and point estimates and 95\% Wald intervals of HR. As can be seen, various covariate adjustment methods yield very similar results across different $p$'s in this case.

\begin{table}[!htb]
\centering\small
\caption{Results for ACTG175 participants with more than 52 weeks of prior antiretroviral therapy.}
\label{tab:actg175-z3-appendix}
\setlength{\tabcolsep}{4pt}
\renewcommand{\arraystretch}{1}
\begin{tabular}{@{}crrrrrrr@{}}
\toprule
\multicolumn{8}{@{}l}{\textbf{(a) Log-rank tests}} \\
 & $p$ & $\hat\chi_{\lr}$ & $\hat\chi_{\ols}$ & $\hat\chi_{\km}$
 & $\hat\chi_{\loo}$ & $\hat\chi_{\cloo}$ & $\hat\chi_{\ploo}$ \\
\midrule
\multirow{3}{*}{$\sqrt{n}\hat U$}
 & 5  & \multirow{3}{*}{-1.2919}
 & -1.2971 & -1.2971 & -1.2966 & -1.2923 & -1.2915 \\
 & 8  & & -1.3101 & -1.3101 & -1.3070 & -1.2992 & -1.2984 \\
 & 14 & & -1.2844 & -1.2844 & -1.2811 & -1.2768 & -1.2767 \\
\addlinespace[2pt]
\multirow{3}{*}{$\hat\sigma$}
 & 5  & \multirow{3}{*}{0.2895}
 & 0.2742 & 0.2781 & 0.2774 & 0.2770 & 0.2770 \\
 & 8  & & 0.2724 & 0.2783 & 0.2778 & 0.2775 & 0.2775 \\
 & 14 & & 0.2701 & 0.2800 & 0.2802 & 0.2798 & 0.2794 \\
\addlinespace[2pt]
\multirow{3}{*}{$\sqrt{n}\hat U/\hat\sigma$}
 & 5  & \multirow{3}{*}{-4.463}
 & -4.730 & -4.664 & -4.675 & -4.665 & -4.663 \\
 & 8  & & -4.809 & -4.708 & -4.706 & -4.682 & -4.679 \\
 & 14 & & -4.755 & -4.587 & -4.572 & -4.562 & -4.569 \\
\midrule
\multicolumn{8}{@{}l}{\textbf{(b) HR estimates (95\% Wald CIs)}} \\
\multicolumn{2}{r}{$p$}
 & \multicolumn{2}{c}{$\hat{\lambda}_{\lr}$}
 & \multicolumn{2}{c}{$\hat{\lambda}_{\ols}$}
 & \multicolumn{2}{c@{}}{$\hat{\lambda}_{\ploo}$} \\
\midrule
\multicolumn{2}{r}{5}
 & \multicolumn{2}{c}{\multirow{3}{*}{0.477 (0.342, 0.665)}}
 & \multicolumn{2}{c}{0.478 (0.349, 0.654)}
 & \multicolumn{2}{c@{}}{0.477 (0.347, 0.655)} \\
\multicolumn{2}{r}{8}
 & \multicolumn{2}{c}{}
 & \multicolumn{2}{c}{0.473 (0.347, 0.646)}
 & \multicolumn{2}{c@{}}{0.474 (0.345, 0.652)} \\
\multicolumn{2}{r}{14}
 & \multicolumn{2}{c}{}
 & \multicolumn{2}{c}{0.477 (0.350, 0.650)}
 & \multicolumn{2}{c@{}}{0.478 (0.347, 0.659)} \\
\bottomrule
\end{tabular}
\end{table}

\end{document}